 \documentclass[sigconf,noacm]{aamas} 

\usepackage{balance} 

\newcommand{\conv}{\operatorname{conv}}
\newcommand{\dist}{\operatorname{dist}}
\newcommand{\diam}{\operatorname{diam}}

\setcopyright{none}
\makeatletter
\renewcommand{\footnotetextcopyrightpermission}[1]{}
\makeatother
\AtBeginDocument{%
    \fancypagestyle{standardpagestyle}{%
        \fancyhf{}
        \fancyfoot[C]{\thepage}

    }
    \fancypagestyle{firstpagestyle}{%
        \fancyhf{}
        \fancyfoot[C]{\thepage}

    }
    \pagestyle{standardpagestyle}
}

\title{Goldstein Equilibrium for Two-Player Lipschitz Games: Theory and Certification}

\author{Moran Koren, Ayal Taitler}
\affiliation{
  \institution{Ben-Gurion University of the Negev}
  \city{Beer Sheva}
  \country{Israel}}
\email{\{korenmor, ataitler\}@bgu.ac.il}

\begin{abstract}
We introduce Goldstein equilibrium, a finite-scale first-order solution
concept for two-player Lipschitz games with possibly nonsmooth and
nonconvex losses. The construction applies Goldstein stationarity to
each player's own loss while holding the opponent fixed, and differs
from a weaker projected variant obtained from the joint Clarke
subdifferential. We establish existence of projected Goldstein
equilibrium under compact convex strategy sets and Lipschitz
continuity, and existence of Goldstein equilibrium under an additional
closed-graph condition on the partial Clarke maps. Under the same
condition, vanishing neighborhood radii and residual tolerances
recover Clarke-stationary equilibrium, while a counterexample shows
that this limiting implication can otherwise fail. Own-variable
convexity further yields an explicit approximate-Nash guarantee.
To make the concept operational, we derive a finite-sample certificate
based on convex combinations of nearby gradients. The certificate
provides an upper bound on each player's Goldstein residual and a
joint equilibrium tolerance. The guarantee is one-sided, and a
positive certificate remains compatible with a zero true residual.
We instantiate the framework for a class of neural-network adversarial
games and evaluate the certificates in generative adversarial
training. Across several training procedures, discriminator
certificates consistently distinguish trained checkpoints from
null baselines, while small generator certificates coexist with
severe mode collapse, illustrating the distinction between
first-order certification and strategy quality.
\end{abstract}


\newcommand{\BibTeX}{\rm B\kern-.05em{\sc i\kern-.025em b}\kern-.08em\TeX}

\newtheorem{assumption}{Assumption}

\begin{document}




\maketitle 


\section{Introduction}
\label{sec:intro}

Many learning problems involving interacting agents lead to
two-player games with nonconvex and nonsmooth objectives.
Generative adversarial networks (GANs) provide a representative
example. Neural-network parameterizations introduce nonconvexity,
ReLU activations introduce nonsmoothness, and the non-saturating
generator objective makes the resulting game general-sum.
A pure Nash equilibrium of a GAN parameter game need not
exist~\cite{FarniaOzdaglar2020}, while local minimax notions
may fail to exist or be computationally difficult to obtain
in nonconvex-nonconcave games
\cite{JinNetrapalliJordan2020,DaskalakisSkoulakisZampetakis2021}.

Alternative solution concepts based on first-order optimality
include first-order Nash equilibrium in smooth min-max games
\cite{NouiehedSanjabiHuangLeeRazaviyayn2019}, quasi-Nash
equilibrium~\cite{PangScutari2011}, and differential
characterizations of local Nash
equilibrium~\cite{RatliffBurdenSastry2016}.
Jiang and Chen~\cite{JiangChen2023} develop generalized
optimality conditions for nonsmooth sequential minimax problems.
For simultaneous general-sum games, a natural approach is to
impose Clarke stationarity on each player's loss while holding
the opponent fixed~\cite{Clarke1990}. However, even for a single
Lipschitz objective, approximate Clarke stationarity presents
computational challenges
\cite{ZhangLinJegelkaSraJadbabaie2020,KornowskiShamir2021}.
This raises the question of how to formulate a first-order
equilibrium concept that accommodates nonsmooth strategic
interactions and permits finite-scale certification.

We introduce \emph{Goldstein equilibrium}, a finite-scale
first-order solution concept for two-player Lipschitz games
based on Goldstein stationarity~\cite{Goldstein1977}.
Each player's loss is evaluated with the opponent held fixed,
and first-order information is collected from a neighborhood
of that player's strategy. The neighborhood radius $\delta$
controls the scale of this evaluation, while $\varepsilon$
determines the permitted stationarity residual.

In nonsmooth games, taking a player's own-variable Clarke
subdifferential need not agree with projecting the joint
Clarke subdifferential onto that player's coordinates.
We therefore distinguish Goldstein equilibrium from a weaker
\emph{projected Goldstein equilibrium}. We establish existence
of the projected notion under compact convex strategy sets
and Lipschitz continuity, and existence of Goldstein equilibrium
under an additional closed-graph condition on the partial Clarke
maps. Under the same condition, vanishing neighborhood radii
and residual tolerances recover Clarke-stationary equilibrium.
A counterexample demonstrates that this limiting implication
can fail under Lipschitz continuity alone. Own-variable convexity
over the relevant neighborhood further yields an explicit
approximate-Nash guarantee.

We develop a finite-sample certificate based on convex
combinations of nearby gradients. The maximum of the two
player-specific upper bounds on the Goldstein residuals
provides a certified equilibrium tolerance at an observed
strategy profile. The guarantee is one-sided. A sufficiently
small certificate establishes approximate Goldstein equilibrium
at the requested tolerance, while a positive certificate
remains compatible with a zero true residual.

We illustrate the framework in adversarial learning by
establishing Lipschitz regularity for a class of neural-network
games and evaluating the certificates on held-out empirical
objectives. Certified tolerances vary across training procedures
and discriminator activations. Discriminator certificates
consistently distinguish trained checkpoints from null
constructions, while small generator certificates can coexist
with severe mode collapse, illustrating the distinction between
first-order certification and strategy quality.
\section{Lipschitz Games and Goldstein Equilibrium}
\label{sec:goldstein_equilibrium}

We consider a two-player game in which each player selects a strategy
from a compact convex set and may have a nonsmooth, nonconvex loss.
We first introduce the required nonsmooth first-order objects and then
define Goldstein equilibrium. A distinction between two natural
extensions of Goldstein stationarity to games will be important
throughout the paper.

\subsection{Lipschitz Game Setting}
\label{sec:game_setting}

Let the two players choose strategies
$x_1\in X_1\subset\mathbb{R}^{d_1}$ and
$x_2\in X_2\subset\mathbb{R}^{d_2}$, where both $X_1$ and $X_2$ are
nonempty, compact, and convex. We write
\begin{equation*}
    X:=X_1\times X_2,
    \qquad
    x=(x_1,x_2)\in X.
\end{equation*}
Player $i\in\{1,2\}$ has payoff
$u_i:X\rightarrow\mathbb{R}$ and corresponding loss
\begin{equation*}
    \ell_i(x_1,x_2):=-u_i(x_1,x_2).
\end{equation*}
Since our first-order conditions are stated for minimization, we work with the losses throughout. We assume below that these losses admit Lipschitz extensions to an open neighborhood of $X$.

We impose the following regularity assumption.

\begin{assumption}[Lipschitz game]
\label{ass:lipschitz_game}
There exists an open set
$U\subset\mathbb{R}^{d_1+d_2}$ containing $X$ such that each loss
admits a Lipschitz extension $\ell_i:U\rightarrow\mathbb{R}$, $i\in\{1,2\}$.
Moreover, we denote by $L_1,L_2<\infty$ corresponding uniform
own-variable Lipschitz constants, so that
\begin{equation*}
    |\ell_1(x_1,x_2)-\ell_1(y_1,x_2)|
    \le L_1\|x_1-y_1\|
\end{equation*}
for all $(x_1,x_2),(y_1,x_2)\in U$, and
\begin{equation*}
    |\ell_2(x_1,x_2)-\ell_2(x_1,y_2)|
    \le L_2\|x_2-y_2\|
\end{equation*}
for all $(x_1,x_2),(x_1,y_2)\in U$.

Since $X$ is compact and $U$ is open, there exists $\delta_0>0$ such
that the closed $\delta_0$-neighborhood of $X$ is contained in $U$.
Throughout the paper, $\delta\in[0,\delta_0]$ denotes the Goldstein
neighborhood radius.
\end{assumption}

The neighborhood assumption ensures that Goldstein subdifferentials
are well defined even at boundary points of the feasible sets.

\subsection{Clarke and Goldstein Subdifferentials}
\label{sec:nonsmooth_tools}

Let $V\subset\mathbb{R}^d$ be open and let
$f:V\rightarrow\mathbb{R}$ be locally Lipschitz.
Its Clarke subdifferential at $x\in V$ is denoted by
$\partial f(x)$ \cite{Clarke1990}. It is a nonempty, compact, convex
set and reduces to $\{\nabla f(x)\}$ when $f$ is continuously
differentiable in a neighborhood of $x$.

For $\delta\ge0$ such that the closed ball
$\overline{B}_\delta(x)$ is contained in $V$, the Goldstein
$\delta$-subdifferential is \cite{Goldstein1977}
\begin{equation*}
    \partial_\delta f(x)
    :=
    \conv
    \bigcup_{\|y-x\|\le\delta}
    \partial f(y),
\end{equation*}
where $\conv(\cdot)$ denotes the convex hull.
Thus, rather than using first-order information only at a single
point, the Goldstein construction collects subgradients from a
neighborhood of radius $\delta$. In particular,
$\partial_0 f(x)=\partial f(x)$.

For a nonempty closed convex set $C$, we use the normal cone
\begin{equation*}
    N_C(x)
    :=
    \left\{
        v:\langle v,y-x\rangle\le0
        \quad\forall y\in C
    \right\},
    \qquad x\in C,
\end{equation*}
where $\langle\cdot,\cdot\rangle$ denotes the Euclidean inner product.

Accordingly, the constrained Goldstein residual of $f$ at $x\in C$ is
\begin{equation*}
    \dist
    \bigl(
        0,\partial_\delta f(x)+N_C(x)
    \bigr),
\end{equation*}
where $\dist(x,S):=\inf_{s\in S}\|x-s\|$ denotes the distance from
$x$ to the set $S$.
When this quantity is at most $\varepsilon$, $x$ is
$(\delta,\varepsilon)$-Goldstein stationary. At
$\delta=\varepsilon=0$, this reduces to the usual constrained Clarke
stationarity condition.

\subsection{Per-Player Goldstein Equilibrium}
\label{sec:per_player_ge}

To extend Goldstein stationarity to a two-player game, we evaluate each
player's loss while holding the opponent fixed. For player~1, define
\begin{equation*}
\partial_{\delta}^{x_1}
\ell_1(\cdot,x_2)(x_1)
:=
\conv
\bigcup_{\|y_1-x_1\|\le\delta}
\partial
\ell_1(\cdot,x_2)(y_1),
\end{equation*}
where the subdifferential on the right-hand side is taken with respect
to the first argument only. Similarly, for player~2,
\begin{equation*}
\partial_{\delta}^{x_2}
\ell_2(x_1,\cdot)(x_2)
:=
\conv
\bigcup_{\|y_2-x_2\|\le\delta}
\partial
\ell_2(x_1,\cdot)(y_2).
\end{equation*}

\begin{definition}[Goldstein equilibrium]
\label{def:goldstein_equilibrium}
A profile $x^*=(x_1^*,x_2^*)\in X$ is a
\emph{$(\delta,\varepsilon)$-Goldstein equilibrium} if the following
two conditions hold:

\begin{enumerate}
    \item Player~1 is $(\delta,\varepsilon)$-Goldstein stationary
    with respect to its own strategy while player~2 is fixed at
    $x_2^*$:
    \begin{equation*}
        \dist
        \left(
            0,\,
            \partial_{\delta}^{x_1}
            \ell_1(\cdot,x_2^*)(x_1^*)
            +N_{X_1}(x_1^*)
        \right)
        \le \varepsilon.
    \end{equation*}

    \item Player~2 is $(\delta,\varepsilon)$-Goldstein stationary
    with respect to its own strategy while player~1 is fixed at
    $x_1^*$:
    \begin{equation*}
        \dist
        \left(
            0,\,
            \partial_{\delta}^{x_2}
            \ell_2(x_1^*,\cdot)(x_2^*)
            +N_{X_2}(x_2^*)
        \right)
        \le \varepsilon.
    \end{equation*}
\end{enumerate}

We denote the set of such profiles by
$\mathrm{GE}_{\delta,\varepsilon}$.
\end{definition}

The definition is player-wise: when evaluating one player, the
opponent remains fixed and only that player's strategy is perturbed.
Equivalently, each condition requires the existence of a convex
combination of nearby own-loss subgradients that, after the feasibility
correction represented by the normal cone, has norm at most
$\varepsilon$. It does not require every nearby subgradient to be
small.

For interior points of $X_1$ and $X_2$, the corresponding normal cones
are $\{0\}$, and the conditions reduce to distances from the origin to
the players' Goldstein subdifferentials. The normal-cone terms account
for constrained strategies and permit first-order optimality at the
boundary.

\subsection{Projected Goldstein Equilibrium}
\label{sec:projected_ge}

There is a second natural way to construct a player-wise first-order
condition. Instead of fixing the opponent and taking the Clarke
subdifferential of the resulting one-player slice, one may first take
the Clarke subdifferential of the joint loss and then project it onto
the coordinates of the corresponding player.

Let
\begin{equation*}
    \pi_1:\mathbb{R}^{d_1+d_2}\rightarrow\mathbb{R}^{d_1},
    \qquad
    \pi_2:\mathbb{R}^{d_1+d_2}\rightarrow\mathbb{R}^{d_2}
\end{equation*}
denote the coordinate projections. The corresponding projected
Goldstein sets are
\begin{equation*}
    \pi_1\partial_\delta\ell_1(x_1,x_2),
    \qquad
    \pi_2\partial_\delta\ell_2(x_1,x_2).
\end{equation*}

\begin{definition}[Projected Goldstein equilibrium]
\label{def:projected_ge}
A profile $x^*=(x_1^*,x_2^*)\in X$ is a
\emph{projected $(\delta,\varepsilon)$-Goldstein equilibrium} if the
following two conditions hold:

\begin{enumerate}
    \item Player~1 satisfies the projected
    $(\delta,\varepsilon)$-Goldstein condition:
    \begin{equation*}
        \dist
        \left(
            0,\,
            \pi_1\partial_\delta\ell_1(x^*)
            +N_{X_1}(x_1^*)
        \right)
        \le\varepsilon.
    \end{equation*}

    \item Player~2 satisfies the projected
    $(\delta,\varepsilon)$-Goldstein condition:
    \begin{equation*}
        \dist
        \left(
            0,\,
            \pi_2\partial_\delta\ell_2(x^*)
            +N_{X_2}(x_2^*)
        \right)
        \le\varepsilon.
    \end{equation*}
\end{enumerate}

We denote the set of such profiles by
$\mathrm{PGE}_{\delta,\varepsilon}$.
\end{definition}

The two equilibrium notions need not coincide. For a locally Lipschitz
function $f(x_1,x_2)$,
\begin{equation*}
    \partial f(\cdot,x_2)(x_1)
    \subseteq
    \pi_1\partial f(x_1,x_2),
\end{equation*}
and analogously for the second variable. Consequently, the projected
construction may contain first-order directions that do not arise when
the opponent is held fixed, and the inclusion may be strict.

For example, consider $f(x,y)=2x+|x-y|-|x+y|.$
At $(0,0)$, the $x$-slice is $f(x,0)=2x,$
and therefore $\partial f(\cdot,0)(0)=\{2\}.$
In contrast, the projection of the joint Clarke subdifferential onto
the $x$ coordinate is $\pi_1\partial f(0,0)=[0,4],$
where the first coordinate is identified with $x$. Thus, at
$\delta=0$, the projected construction contains the zero direction in
the $x$ coordinate, whereas the own-variable construction does not.

The inclusion between the Clarke constructions also carries over to
their Goldstein enlargements. For the first player,
\begin{equation*}
    \partial_{\delta}^{x_1}
    \ell_1(\cdot,x_2)(x_1)
    \subseteq
    \pi_1\partial_\delta\ell_1(x_1,x_2),
\end{equation*}
and analogously for the second player. Hence,
\begin{equation*}
    \mathrm{GE}_{\delta,\varepsilon}
    \subseteq
    \mathrm{PGE}_{\delta,\varepsilon}.
\end{equation*}

The per-player Goldstein equilibrium is therefore the stronger
game-theoretic notion: it evaluates first-order stationarity with
respect to a player's own strategy while the opponent remains fixed.
The projected Goldstein equilibrium is weaker, but, as shown in the
next section, this distinction has important consequences for
existence.

\section{Theoretical Properties}
\label{sec:theoretical_properties}

We establish existence, limiting behavior, and the relation of
Goldstein equilibrium to Nash equilibrium. Full proofs are
provided in the supplementary material.

\subsection{Closed-Graph Condition}
\label{sec:closed_graph}

At $\delta=\varepsilon=0$, Goldstein equilibrium reduces to
player-wise Clarke stationarity. We call
$x^*=(x_1^*,x_2^*)\in X$ a \emph{Clarke-stationary equilibrium}
if
\begin{equation*}
    0\in
    \partial\ell_1(\cdot,x_2^*)(x_1^*)+N_{X_1}(x_1^*),
\end{equation*}
and
\begin{equation*}
    0\in
    \partial\ell_2(x_1^*,\cdot)(x_2^*)+N_{X_2}(x_2^*).
\end{equation*}

We introduce a sufficient regularity condition for existence
and limiting behavior. Intuitively, the closed-graph property
ensures that when strategy profiles and corresponding valid
subgradients converge, the limiting subgradient remains valid
at the limiting profile.

\begin{assumption}[Closed partial-subdifferential graph]
\label{ass:closed_graph}
The mappings
\begin{equation*}
    F_1(x):=\partial\ell_1(\cdot,x_2)(x_1),
    \qquad
    F_2(x):=\partial\ell_2(x_1,\cdot)(x_2)
\end{equation*}
have closed graphs on the closed $\delta_0$-neighborhood of
$X$. Specifically, for each $i\in\{1,2\}$ and every sequence
$x^{(k)}=(x_1^{(k)},x_2^{(k)})$ in this neighborhood,
\begin{equation*}
    x^{(k)}\to x,
    \qquad
    g_i^{(k)}\to g_i,
    \qquad
    g_i^{(k)}\in F_i(x^{(k)})
\end{equation*}
imply $g_i\in F_i(x)$.
\end{assumption}

This condition concerns the joint dependence of each player's
own-variable subdifferential on both strategies, allowing the
opponent's strategy to vary along the convergent sequence.

\begin{proposition}
\label{prop:closed_graph_sufficient}
Under Assumption~\ref{ass:lipschitz_game},
Assumption~\ref{ass:closed_graph} holds if, for each player,
at least one of the following conditions is satisfied:
\begin{enumerate}
    \item The loss is convex in that player's own variable on
    an open convex neighborhood containing the relevant
    $\delta_0$-enlargement, for every fixed strategy of the
    opponent.

    \item The loss is continuously differentiable in that
    player's own variable and the corresponding partial
    gradient is jointly continuous in $(x_1,x_2)$.
\end{enumerate}
\end{proposition}

\begin{proof}[Proof Sketch]
Under own-variable convexity, the Clarke and convex
subdifferentials coincide. Joint continuity of the loss
allows passage to the limit in the subgradient inequality.
In the differentiable case,
$F_i(x)=\{\nabla_{x_i}\ell_i(x)\}$, and the result follows
from joint continuity of the partial gradient.
\end{proof}

\subsection{Existence}
\label{sec:existence}

The two subdifferential constructions lead to different
existence guarantees.

\begin{theorem}[Existence of Goldstein equilibrium]
\label{thm:existence}
Suppose Assumption~\ref{ass:lipschitz_game} holds. Then,
for every $\delta\in[0,\delta_0]$ and $\varepsilon\ge0$,
\begin{equation*}
    \mathrm{PGE}_{\delta,\varepsilon}\neq\emptyset.
\end{equation*}
If Assumption~\ref{ass:closed_graph} also holds, then
\begin{equation*}
    \mathrm{GE}_{\delta,\varepsilon}\neq\emptyset.
\end{equation*}
\end{theorem}

\begin{proof}[Proof Sketch]
We first establish projected equilibrium existence at
$\delta=\varepsilon=0$ through a fixed-point construction.
Define the projected Clarke subdifferentials
\begin{equation*}
    \Phi_1(x):=\pi_1\partial\ell_1(x),
    \qquad
    \Phi_2(x):=\pi_2\partial\ell_2(x),
\end{equation*}
and their Cartesian product
$\Phi(x):=\Phi_1(x)\times\Phi_2(x)$.
Each $g=(g_1,g_2)\in\Phi(x)$ contains one projected
subgradient for each player.

The Clarke subdifferentials have nonempty, compact, convex
values and closed graphs. Uniform boundedness of the
subgradients under Assumption~\ref{ass:lipschitz_game}
ensures that these properties carry over to the projected
mappings. Let $\overline{B}\subset\mathbb{R}^{d_1+d_2}$
be a closed ball containing $\Phi(x)$ for every $x\in X$.

Let $\Pi_X$ denote Euclidean projection onto $X$ and define
the auxiliary mapping
\begin{equation*}
    H:X\times\overline{B}
    \rightrightarrows X\times\overline{B},
\end{equation*}
by
\begin{equation*}
    H(x,g):=\{\Pi_X(x-g)\}\times\Phi(x).
\end{equation*}
Here, $\rightrightarrows$ denotes a set-valued mapping.
The first component projects the updated strategy profile
onto $X$, while the second collects the admissible
subgradient profiles at $x$.

Since $\Pi_X$ is continuous and $\Phi$ has a closed graph,
$H$ has a closed graph and nonempty, compact, convex values.
The domain $X\times\overline{B}$ is compact and convex.
The Kakutani--Glicksberg fixed-point
theorem~\cite{Glicksberg1952} therefore yields a fixed
point $(x^*,g^*)\in H(x^*,g^*)$ satisfying
\begin{equation*}
    x^*=\Pi_X(x^*-g^*),
    \qquad
    g^*\in\Phi(x^*).
\end{equation*}
The projection characterization gives
$-g^*\in N_X(x^*)$. Since
$N_X(x^*)=N_{X_1}(x_1^*)\times N_{X_2}(x_2^*)$,
we obtain
\begin{equation*}
    0\in\Phi_i(x^*)+N_{X_i}(x_i^*),
    \qquad i\in\{1,2\}.
\end{equation*}
Thus $x^*\in\mathrm{PGE}_{0,0}$ and hence
$x^*\in\mathrm{PGE}_{\delta,\varepsilon}$ for every
admissible $(\delta,\varepsilon)$.

For Goldstein equilibrium, replace $\Phi_i$ by $F_i$.
Assumption~\ref{ass:closed_graph} supplies the required
closed graphs, while the remaining properties follow from
Assumption~\ref{ass:lipschitz_game}. The same argument yields
$x^*\in\mathrm{GE}_{0,0}$ and therefore
$x^*\in\mathrm{GE}_{\delta,\varepsilon}$.
\end{proof}

\subsection{Hierarchy and Limiting Behavior}
\label{sec:limits}

Goldstein equilibrium becomes weaker as either the neighborhood
radius or the residual tolerance increases.

\begin{proposition}[Hierarchy]
\label{prop:hierarchy}
If
\begin{equation*}
    0\le\delta\le\delta'\le\delta_0,
    \qquad
    0\le\varepsilon\le\varepsilon',
\end{equation*}
then
\begin{equation*}
    \mathrm{GE}_{\delta,\varepsilon}
    \subseteq
    \mathrm{GE}_{\delta',\varepsilon'},
    \qquad
    \mathrm{PGE}_{\delta,\varepsilon}
    \subseteq
    \mathrm{PGE}_{\delta',\varepsilon'}.
\end{equation*}
In particular, every Clarke-stationary equilibrium belongs to
$\mathrm{GE}_{\delta,\varepsilon}$ for every admissible
$(\delta,\varepsilon)$.
\end{proposition}

\begin{proof}[Proof Sketch]
Increasing $\delta$ enlarges the relevant Goldstein
subdifferentials, while increasing $\varepsilon$ relaxes
the residual condition.
\end{proof}

Under the closed-graph condition, Clarke stationarity is
recovered as both approximation parameters vanish.

\begin{theorem}[Limit of Goldstein equilibrium]
\label{thm:ge_limit}
Suppose Assumptions~\ref{ass:lipschitz_game} and
\ref{ass:closed_graph} hold. Let
\begin{equation*}
    x^{(k)}\in\mathrm{GE}_{\delta_k,\varepsilon_k},
    \qquad
    x^{(k)}\to x^\infty,
\end{equation*}
where $\delta_k\to0$ and $\varepsilon_k\to0$.
Then $x^\infty$ is a Clarke-stationary equilibrium.
\end{theorem}

\begin{proof}[Proof Sketch]
Consider player~1. There exist
\begin{equation*}
    h_1^{(k)}
    \in
    \partial_{\delta_k}^{x_1}
    \ell_1(\cdot,x_2^{(k)})(x_1^{(k)}),
    \qquad
    n_1^{(k)}\in N_{X_1}(x_1^{(k)})
\end{equation*}
such that $\|h_1^{(k)}+n_1^{(k)}\|\le\varepsilon_k$.
By Carath\'eodory's theorem~\cite{BoydVandenberghe2004},
$h_1^{(k)}$ is a convex combination of at most $d_1+1$
Clarke subgradients evaluated within distance $\delta_k$
of $x_1^{(k)}$, with player~2 fixed at $x_2^{(k)}$.

These subgradients are uniformly bounded, and their evaluation
profiles converge to $x^\infty$ as $\delta_k\to0$.
Passing to a common convergent subsequence of the subgradients
and convex coefficients, Assumption~\ref{ass:closed_graph}
ensures that each limiting subgradient belongs to
$F_1(x^\infty)$. By convexity,
\begin{equation*}
    h_1^{(k)}\to h_1^\infty\in F_1(x^\infty).
\end{equation*}
Since $\varepsilon_k\to0$, we have
$n_1^{(k)}\to-h_1^\infty$ along the same subsequence.
Closedness of the normal-cone graph therefore gives
\begin{equation*}
    0\in F_1(x^\infty)+N_{X_1}(x_1^\infty).
\end{equation*}
The same argument for player~2 establishes the result.
\end{proof}

The conclusion of Theorem~\ref{thm:ge_limit} can fail under
Assumption~\ref{ass:lipschitz_game} alone. Consider the zero-sum
game on $X_1=X_2=[-1,1]$ with $\ell_1=f$, $\ell_2=-f$, and
\begin{equation*}
    f(x_1,x_2)=2x_1+|x_1-x_2|-|x_1+x_2|.
\end{equation*}
Both losses are globally Lipschitz. For $x_2>0$,
$f(x_1,x_2)=0$ whenever $|x_1|\le x_2$, while
$f(0,x_2)=0$ for every $x_2$. Thus, for
\begin{equation*}
    x^{(k)}=(0,1/k),
    \qquad
    0<\delta_k<\min\{1/k,\delta_0\},
\end{equation*}
both players have zero own-variable Goldstein residual,
giving $x^{(k)}\in\mathrm{GE}_{\delta_k,0}$.

However, $x^{(k)}\to(0,0)$ and $f(x_1,0)=2x_1$.
Since $N_{X_1}(0)=\{0\}$, the limiting profile fails
Clarke stationarity for player~1. Indeed,
\begin{equation*}
    F_1(0,1/k)=\{0\},
    \qquad
    F_1(0,0)=\{2\},
\end{equation*}
demonstrating the failure of Assumption~\ref{ass:closed_graph}.
Goldstein equilibrium exists in this game, although
Lipschitz continuity alone does not ensure the preservation
of stationarity under limits.

\subsection{Relation to Nash Equilibrium}
\label{sec:relation_nash}

Goldstein equilibrium is a first-order notion in a general
nonconvex game. Under own-variable convexity, however, it
controls unilateral improvement. Let
\begin{equation*}
    D_i:=\diam(X_i),
    \qquad
    X_i^{\delta_0}:=
    \{z_i:\dist(z_i,X_i)\le\delta_0\}.
\end{equation*}

\begin{theorem}[Approximate Nash equilibrium]
\label{thm:approx_nash}
Suppose Assumption~\ref{ass:lipschitz_game} holds and there
exist open convex sets $V_i\supset X_i^{\delta_0}$ such that
$\ell_1(\cdot,x_2)$ is convex on $V_1$ for every $x_2\in X_2$,
and $\ell_2(x_1,\cdot)$ is convex on $V_2$ for every $x_1\in X_1$.
If $x^*=(x_1^*,x_2^*)\in\mathrm{GE}_{\delta,\varepsilon}$,
then
\begin{equation*}
    \ell_1(x^*)-\ell_1(y_1,x_2^*)
    \le\varepsilon D_1+2L_1\delta
    \qquad\forall y_1\in X_1,
\end{equation*}
and
\begin{equation*}
    \ell_2(x^*)-\ell_2(x_1^*,y_2)
    \le\varepsilon D_2+2L_2\delta
    \qquad\forall y_2\in X_2.
\end{equation*}
Hence $x^*$ is an $\eta$-Nash equilibrium with
\begin{equation*}
    \eta=\max\{\varepsilon D_1+2L_1\delta,\,
               \varepsilon D_2+2L_2\delta\}.
\end{equation*}
\end{theorem}

\begin{proof}[Proof Sketch]
Consider player~1. Choose
\begin{equation*}
    g_1\in
    \partial_\delta^{x_1}
    \ell_1(\cdot,x_2^*)(x_1^*),
    \qquad
    n_1\in N_{X_1}(x_1^*)
\end{equation*}
with $\|g_1+n_1\|\le\varepsilon$.
Writing $g_1$ as a convex combination of subgradients
$v_j\in\partial\ell_1(\cdot,x_2^*)(z_j)$ with
$\|z_j-x_1^*\|\le\delta$, convexity and $L_1$-Lipschitz
continuity give, for every $y_1\in X_1$,
\begin{equation*}
    \ell_1(y_1,x_2^*)
    \ge
    \ell_1(x^*)+\langle g_1,y_1-x_1^*\rangle-2L_1\delta.
\end{equation*}
Since $\langle n_1,y_1-x_1^*\rangle\le0$ and
$\|y_1-x_1^*\|\le D_1$,
\begin{equation*}
    \langle g_1,y_1-x_1^*\rangle
    \ge-\varepsilon D_1.
\end{equation*}
This yields the stated bound for player~1.
The argument for player~2 is identical.
\end{proof}
\section{GANs as Lipschitz Games}
\label{sec:gan_lipschitz}

We next instantiate the framework for a standard two-player
generative adversarial network. The purpose of this section is not to
analyze GAN training itself, but to verify that a representative
neural-network adversarial game satisfies the regularity assumptions
required above.

\subsection{GAN Game Formulation}
\label{sec:gan_formulation}

Player~1 is the generator and player~2 the discriminator, with
parameters
\begin{equation*}
    \theta_G\in X_G\subset\mathbb{R}^{d_G},
    \qquad
    \theta_D\in X_D\subset\mathbb{R}^{d_D}.
\end{equation*}
We use single-hidden-layer networks
\begin{equation*}
    G_{\theta_G}(z)
    =
    W_2^G
    \tanh(W_1^G z+b_1^G)
    +
    b_2^G,
\end{equation*}
and
\begin{equation*}
    D_{\theta_D}(x)
    =
    \tau\!\left(
        {w_2^D}^{\!\top}
        \sigma_D(W_1^D x+b_1^D)
        +
        b_2^D
    \right),
\end{equation*}
where $\tau$ is the logistic sigmoid and
$\sigma_D\in\{\mathrm{ReLU},\tanh\}$.

Let $p_{\mathrm{data}}$ denote the data distribution and $p_z$ the
latent distribution. We use the standard discriminator loss and the
non-saturating generator loss,
\begin{equation*}
\begin{split}
    \ell_D(\theta_G,\theta_D)
    ={}&
    -\mathbb{E}_{x\sim p_{\mathrm{data}}}
        \log D_{\theta_D}(x) \\
    &-
    \mathbb{E}_{z\sim p_z}
        \log\!\left(
            1-D_{\theta_D}(G_{\theta_G}(z))
        \right),
\end{split}
\end{equation*}
and
\begin{equation*}
    \ell_G(\theta_G,\theta_D)
    =
    -
    \mathbb{E}_{z\sim p_z}
    \log D_{\theta_D}(G_{\theta_G}(z)).
\end{equation*}
Because the generator uses the non-saturating objective,
$\ell_G$ and $\ell_D$ are not negatives of a common function; the
resulting parameter game is therefore general-sum.

For the theoretical analysis, both strategy spaces are Euclidean
parameter cages,
\begin{equation*}
    X_G=\{\theta_G:\|\theta_G\|\le B\},
    \qquad
    X_D=\{\theta_D:\|\theta_D\|\le B\}.
\end{equation*}
These provide compact convex strategy sets. In the experiments, all
reported iterates remain strictly inside the cages, so the associated
normal-cone terms vanish.

\subsection{Regularity and Existence}
\label{sec:gan_regularity}

Let
\begin{equation*}
    \beta:=B+\delta_0,
    \quad
    M_X:=
    \left(
        \mathbb{E}_{x\sim p_{\mathrm{data}}}
        \|x\|^2
    \right)^{1/2},
    \quad
    M_Z:=
    \left(
        \mathbb{E}_{z\sim p_z}
        \|z\|^2
    \right)^{1/2},
\end{equation*}
and assume $M_X,M_Z<\infty$. If the generator hidden layer has width
$h$, then bounded parameters and $|\tanh(\cdot)|\le1$ imply
\begin{equation*}
    \|G_{\theta_G}(z)\|
    \le
    R_\infty
    :=
    \beta(\sqrt{h}+1).
\end{equation*}
Define
\begin{equation*}
    L_s(t)
    :=
    \sqrt{
        (\beta t+\beta)^2
        +
        (\beta t)^2
        +
        \beta^2
        +
        1
    }.
\end{equation*}

\begin{proposition}[Lipschitz GAN losses]
\label{prop:gan_lipschitz}
Suppose the data and latent distributions have finite second moments.
For either $\sigma_D=\mathrm{ReLU}$ or $\sigma_D=\tanh$, the losses
$\ell_G$ and $\ell_D$ are Lipschitz on an open neighborhood of
$X_G\times X_D$. On the closed $\delta_0$-enlargement, valid
own-variable Lipschitz constants are
\begin{equation*}
    L_D
    \le
    L_s(M_X)+L_s(R_\infty) 
    \quad \text{and} \quad
    L_G
    \le
    \beta^2
    \sqrt{
        3\beta^2 M_Z^2
        +
        3\beta^2
        +
        1
    }.
\end{equation*}
\end{proposition}

\begin{proof}[Proof Sketch]
The logistic losses have derivatives bounded by one with respect to
the discriminator score. On the enlarged parameter cages, blockwise
bounds on the discriminator score give $L_s(\|x\|)$, which yields the
stated discriminator constant after taking expectations over real and
generated inputs. For the generator, bounded discriminator parameters,
$\|\tanh'\|_\infty\le1$, and the finite second moment of $z$ give the
stated bound for the composed discriminator score. Full derivations are
given in the supplementary material.
\end{proof}

With a $\tanh$ discriminator, both losses are continuously
differentiable in the network parameters and their partial gradients
are jointly continuous. With a ReLU discriminator, the losses remain
locally Lipschitz but are generally nonsmooth when hidden
pre-activations cross zero. In both cases, the neural-network
parameterization is generally nonconvex in the players' own
parameters, so Theorem~\ref{thm:approx_nash} does not apply.

\begin{corollary}[Existence for the GAN game]
\label{cor:gan_existence}
Under the assumptions of Proposition~\ref{prop:gan_lipschitz},
for both $\sigma_D=\mathrm{ReLU}$ and $\sigma_D=\tanh$,
\begin{equation*}
    \mathrm{PGE}_{\delta,\varepsilon}\neq\varnothing
\end{equation*}
for every $\delta\in[0,\delta_0]$ and $\varepsilon\ge0$.
If $\sigma_D=\tanh$, then also
\begin{equation*}
    \mathrm{GE}_{\delta,\varepsilon}\neq\varnothing
\end{equation*}
for every admissible $(\delta,\varepsilon)$.
\end{corollary}

\begin{proof}[Proof Sketch]
Proposition~\ref{prop:gan_lipschitz} verifies
Assumption~\ref{ass:lipschitz_game}, so projected existence follows
from Theorem~\ref{thm:existence}. For $\sigma_D=\tanh$, joint
continuity of the partial gradients also gives
Assumption~\ref{ass:closed_graph} by
Proposition~\ref{prop:closed_graph_sufficient}, yielding existence of a Goldstein equilibrium.
\end{proof}

For the ReLU discriminator, the smooth sufficient condition of Proposition~\ref{prop:closed_graph_sufficient} does not apply, and we do not otherwise establish Assumption~\ref{ass:closed_graph}. Thus projected Goldstein equilibrium existence is guaranteed, while Goldstein equilibrium existence is not established here.
\section{Finite-Sample Certification}
\label{sec:certification}

We construct a finite-sample upper bound on the Goldstein residual,
allowing approximate Goldstein equilibrium to be certified at an
observed checkpoint.

\subsection{Conservative Certificate}
\label{sec:conservative_certificate}

Consider one player with strategy $\theta\in X$ and loss $\ell$,
with the opponent held fixed. For $\delta\in(0,\delta_0]$, sample
$y_1,\ldots,y_K$ independently from an absolutely continuous
distribution supported on $0<\|y-\theta\|\le\delta$.
By Rademacher's theorem, the gradients
$g_k:=\nabla\ell(y_k)$ exist with probability one.

For each sampled gradient, define the normal-cone correction
\begin{equation*}
    n_k\in\operatorname*{arg\,min}_{n\in N_X(\theta)}
    \|g_k+n\|,
    \qquad
    \widetilde g_k:=g_k+n_k.
\end{equation*}
The finite-sample certificate is
\begin{equation*}
    \widehat{\varepsilon}
    :=
    \dist
    \left(
        0,\,
        \conv\{\widetilde g_1,\ldots,\widetilde g_K\}
    \right).
\end{equation*}

\begin{proposition}[Conservative finite-sample certificate]
\label{prop:certificate}
With probability one,
\begin{equation*}
    \dist
    \left(
        0,\,
        \partial_\delta\ell(\theta)+N_X(\theta)
    \right)
    \le\widehat{\varepsilon}.
\end{equation*}
\end{proposition}

\begin{proof}
Almost surely, $g_k\in\partial\ell(y_k)
\subseteq\partial_\delta\ell(\theta)$ for every $k$.
Since $\partial_\delta\ell(\theta)+N_X(\theta)$ is convex,
\begin{equation*}
    \conv\{\widetilde g_1,\ldots,\widetilde g_K\}
    \subseteq
    \partial_\delta\ell(\theta)+N_X(\theta).
\end{equation*}
Taking distances from the origin proves the claim.
\end{proof}

\subsection{Practical Computation}
\label{sec:certificate_computation}

We sample directions uniformly on the unit sphere and radii
uniformly on $(0,\delta]$. Excluding the center avoids evaluating
automatic differentiation at potentially nondifferentiable ReLU
checkpoints, where the returned vector need not be a Clarke
subgradient.

The minimum-norm point of the sampled convex hull is approximated
using Frank--Wolfe. Since every iterate belongs to this hull, its
norm remains a valid upper bound by
Proposition~\ref{prop:certificate}. We use
$\widehat{\varepsilon}$ also for this computed upper bound.
All reported checkpoints lie strictly inside the parameter cages,
so the normal-cone corrections vanish.

Unlike a gradient norm evaluated at a single point, the certificate
allows cancellation among gradients sampled within a prescribed
neighborhood, capturing first-order stationarity at scale $\delta$.

\subsection{Interpretation of the Certificate}
\label{sec:certificate_interpretation}

At each checkpoint, we compute certificates
$\widehat{\varepsilon}_G$ and $\widehat{\varepsilon}_D$
separately, perturbing only the corresponding player's parameters.
By Proposition~\ref{prop:certificate} and
Definition~\ref{def:goldstein_equilibrium}, with probability one,
\begin{equation*}
    (\theta_G,\theta_D)
    \in\mathrm{GE}_{\delta,\widehat{\varepsilon}},
    \qquad
    \widehat{\varepsilon}
    :=
    \max\{\widehat{\varepsilon}_G,
           \widehat{\varepsilon}_D\}.
\end{equation*}

Thus, for any prescribed tolerance $\varepsilon$,
$\widehat{\varepsilon}\le\varepsilon$ certifies a
$(\delta,\varepsilon)$-Goldstein equilibrium. If
$\widehat{\varepsilon}>\varepsilon$, the test is inconclusive.
In particular, a positive certificate is compatible with a zero
true residual, since finite sampling and incomplete optimization
may both loosen the bound.

The guarantee applies to the fixed held-out empirical game used
for certification and does not directly extend to the population
game. It provides neither a Nash-gap estimate nor a measure of
generator quality.
\section{Experiments}
\label{sec:experiments}

We evaluate the finite-sample certificate introduced in
Section~\ref{sec:certification} in adversarial learning through
three research questions.

\begin{itemize}
    \item \textbf{RQ1:} How do the player certificates evolve
    during training, and what equilibrium tolerance can be
    certified at the terminal checkpoint?

    \item \textbf{RQ2:} Do the certificates distinguish trained
    checkpoints from alternative parameter configurations
    controlling for parameter scale, location, or loss?

    \item \textbf{RQ3:} How do generator certificates relate
    to the quality of the generated distribution?
\end{itemize}

\subsection{Experimental Setup}
\label{sec:experimental_setup}

We use the 8-Gaussians benchmark, consisting of eight isotropic
Gaussian components equally spaced on a circle of radius~$2$,
each with standard deviation $0.05$. Both the data and latent
spaces are two-dimensional, with $z\sim\mathcal{N}(0,I_2)$.
We use the architectures of Section~\ref{sec:gan_formulation},
with hidden widths $h\in\{64,128\}$, a $\tanh$ generator,
and either a ReLU or $\tanh$ discriminator.

Training uses mini-batches of size $128$, learning rate
$\eta=10^{-3}$, $T=1000$ training rounds, and parameter cages
of radius $B=10$. All reported iterates remain strictly
inside the cages.

We compare \emph{simultaneous GDA}, which updates both players
using gradients at the current profile; \emph{$k$-step
discriminator training}, which performs $k=5$ discriminator
updates per generator update; and \emph{extragradient}, which
evaluates update gradients at a look-ahead profile. The
procedures differ in the number of gradient evaluations per
round. Each activation and training procedure is evaluated
over $13$ seeds and both widths, giving $26$ runs per
configuration and $156$ primary runs in total.

We compute the certificates after the first round and every
$100$ rounds thereafter, using $\delta=0.05$ and $K=32$
perturbations per player, with the opponent held fixed.
For each seed, certification uses a fixed held-out batch of
$128$ real samples and $128$ latent draws excluded from
parameter updates. All certificates refer to the corresponding
empirical game.

Generator quality is measured through mode coverage using a
separate fixed set of $512$ latent draws per run. A target
mode is covered if at least one generated sample lies within
Euclidean distance $0.3$ of its Gaussian center.

\subsection{RQ1: Evolution and Terminal Certificates}
\label{sec:rq1_terminal}

\begin{figure}[h]
\centering
\includegraphics[width=\linewidth]{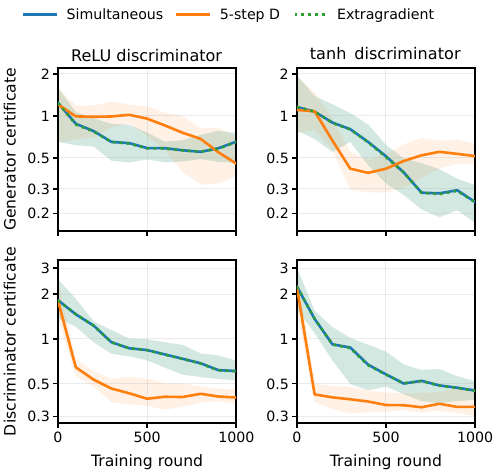}
\caption{Median generator (top) and discriminator (bottom)
certificates during training, with interquartile bands over
$26$ runs. Vertical axes are logarithmic.}
\Description{Four logarithmic-scale panels showing the evolution
of generator and discriminator certificates across training rounds.
The simultaneous GDA and extragradient curves nearly overlap.
Five-step discriminator training produces a steeper early decline
in the discriminator certificate for both activations.}
\label{fig:traj}
\end{figure}

Figure~\ref{fig:traj} shows that certificates generally decrease
during the early stages of training. The $k$-step discriminator
procedure yields the steepest initial decline and the smallest
median terminal discriminator certificate for both activations.
The generator exhibits a different pattern. With ReLU, $k$-step
training also yields the smallest median generator certificate,
whereas with $\tanh$, simultaneous GDA and extragradient attain
smaller terminal values.

\begin{table}[t]
\centering
\caption{Median terminal certificates over $26$ runs at
$\delta=0.05$ and $K=32$. The last column reports the median
of the within-run maxima. Bold entries indicate the smallest
median per activation and column at the displayed precision.}
\label{tab:terminal_residuals}
\begin{tabular*}{\columnwidth}{@{\extracolsep{\fill}}llccc@{}}
\toprule
Activation & Training
& $\widehat{\varepsilon}_G$
& $\widehat{\varepsilon}_D$
& $\widehat{\varepsilon}$ \\
\midrule
ReLU
& Simultaneous
& 0.652 & 0.607 & 0.718 \\
& 5-step D
& \textbf{0.455} & \textbf{0.402} & \textbf{0.490} \\
& Extragradient
& 0.649 & 0.605 & 0.710 \\
\midrule
$\tanh$
& Simultaneous
& \textbf{0.241} & 0.448 & 0.449 \\
& 5-step D
& 0.515 & \textbf{0.348} & 0.527 \\
& Extragradient
& \textbf{0.241} & 0.445 & \textbf{0.445} \\
\bottomrule
\end{tabular*}
\end{table}

Following Section~\ref{sec:certificate_interpretation}, we
compute the joint certificate
$\widehat{\varepsilon}=
\max\{\widehat{\varepsilon}_G,\widehat{\varepsilon}_D\}$
separately for each terminal checkpoint before aggregating
across runs. As shown in Table~\ref{tab:terminal_residuals},
$k$-step training yields the smallest median joint certificate
with ReLU ($0.490$) and the largest with $\tanh$ ($0.527$),
despite attaining the smallest discriminator certificate in
both cases. Simultaneous GDA and extragradient produce
numerically similar certificates across both activations.

By Proposition~\ref{prop:certificate}, these values provide
upper bounds on the corresponding Goldstein residuals.
Although all reported medians are positive, the underlying
residuals may be smaller, including zero. The observed
trajectories therefore do not establish whether training
approaches exact Goldstein equilibrium.

\subsection{RQ2: Comparison with Null Constructions}
\label{sec:rq2_nulls}

We compare each terminal checkpoint against four null
constructions using the same certification procedure.
\emph{Norm} randomizes each player's parameter direction
while preserving its terminal norm. \emph{Cage} samples
parameters uniformly from each player's feasible ball.
\emph{Interp.} combines terminal profiles from different seeds
under the same training procedure, activation, and width,
using a common interpolation weight sampled uniformly from
$[0.25,0.75]$. \emph{Loss} selects the earliest preceding
checkpoint from the same run whose generator evaluation loss
is within $5\%$ of its terminal value, relaxing the tolerance
to $10\%$ if necessary. Both players are evaluated at the
same loss-matched checkpoint.

\begin{figure}[t]
\centering
\includegraphics[width=\linewidth]{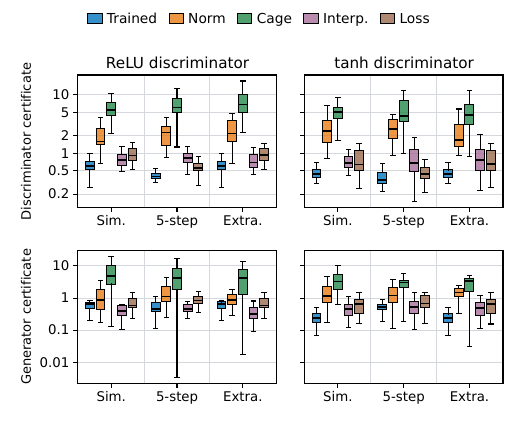}
\caption{Discriminator (top) and generator (bottom) certificates
against four null constructions. Boxes show quartiles over
$26$ runs, with whiskers extending up to $1.5$ IQR.
Outliers are omitted. Vertical axes are logarithmic.}
\Description{Box plots comparing generator and discriminator
certificates at trained terminal checkpoints with matched-norm,
uniform-cage, interpolation, and matched-loss constructions.
Trained discriminator medians lie below all four null medians
in every configuration.}
\label{fig:nulls}
\end{figure}

As shown in Figure~\ref{fig:nulls}, trained discriminator
checkpoints have smaller median certificates than all four
null constructions in every configuration. The separation
is strongest for the matched-norm and uniform-cage
constructions, suggesting that parameter scale alone does
not explain the observed differences.

The generator-side comparison is less consistent. Under
simultaneous GDA with ReLU, the interpolation median is
smaller than the trained median ($0.393$ versus $0.652$).
With $\tanh$, the ordering reverses ($0.461$ versus $0.241$).
These comparisons concern the computed certificates and
do not establish a corresponding ordering of the underlying
Goldstein residuals.

\subsection{RQ3: Generator Certificates and Mode Coverage}
\label{sec:rq3_quality}

\begin{figure}[b]
\centering
\includegraphics[width=\linewidth]{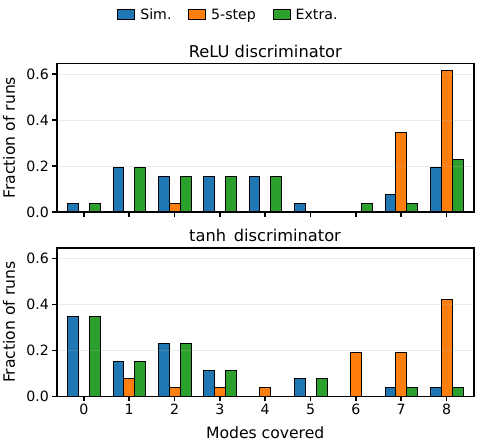}
\caption{Distribution of target modes covered at $T=1000$
over $26$ runs per training procedure and activation.}
\Description{Bar charts showing the fraction of runs covering
each number of target modes, from zero to eight. Five-step
discriminator training covers at least seven modes in 25 of
26 ReLU runs. With tanh, simultaneous GDA and extragradient
each cover at most two modes in 19 of 26 runs.}
\label{fig:modes}
\end{figure}

With a $\tanh$ discriminator, simultaneous GDA and
extragradient attain the smallest median generator certificates
($0.241$), yet both exhibit severe mode collapse.
As shown in Figure~\ref{fig:modes}, each procedure covers at
most two of the eight target modes in $19$ of $26$ runs.
In comparison, $k$-step training yields a larger median
generator certificate ($0.515$) and covers at least six
modes in $21$ of $26$ runs.

With ReLU, $k$-step training achieves both the smallest median
generator certificate and the strongest mode coverage.
It covers all eight modes in $16$ of $26$ runs, compared
with $5$ for simultaneous GDA and $6$ for extragradient.

Thus, smaller generator certificates do not consistently
correspond to better mode coverage. A small certificate
guarantees a small first-order residual for the fixed
empirical loss at the chosen scale, but provides no
corresponding guarantee on the quality of the generated
distribution.

\section{Related Work}
\label{sec:related}
\paragraph{Goldstein stationarity and gradient sampling.}
Goldstein~\cite{Goldstein1977} introduced the
$\delta$-subdifferential for the optimization of Lipschitz
continuous functions, providing a finite-scale relaxation
of Clarke stationarity. Zhang et al.~
\cite{ZhangLinJegelkaSraJadbabaie2020} established
dimension-independent complexity guarantees for finding
$(\delta,\varepsilon)$-Goldstein stationary points and
demonstrated the computational limitations of approximate
Clarke stationarity. Subsequent work further characterized
the oracle complexity of nonsmooth nonconvex optimization
\cite{KornowskiShamir2021,KornowskiShamir2022Smallsubg}.
Gradient sampling methods with complexity guarantees
\cite{DavisDrusvyatskiyLeePadmanabhanYe2022} and practical
methods for computing approximate stationarity
\cite{TianZhouSo2022} have further developed its algorithmic
foundations. The necessity of randomization for obtaining
dimension-independent complexity guarantees has also been
established~\cite{KornowskiShamir2022,
JordanKornowskiLinShamirZampetakis2023}.

Extending these single-objective results to games requires
simultaneous first-order conditions at a common strategy
profile. The dependence of each player's loss on the opponent
introduces additional existence and regularity questions,
since own-variable and projected joint subdifferentials
need not coincide.

\vspace{-2mm}

\paragraph{Equilibrium concepts for nonconvex games.}
The absence of convexity or concavity presents fundamental
challenges to the existence and computation of Nash equilibrium.
Farnia and Ozdaglar~\cite{FarniaOzdaglar2020} demonstrate that
GAN parameter games may fail to admit a pure Nash equilibrium
and propose proximal equilibrium as an alternative.
Jin et al.~\cite{JinNetrapalliJordan2020} introduce local minimax
to characterize local optimality in sequential
nonconvex-nonconcave games. The computational challenges of
constrained minimax optimization have also been investigated
by Daskalakis et al.~\cite{DaskalakisSkoulakisZampetakis2021}.
Other approaches consider mixed strategies over network
parameters~\cite{HsiehLiuCevher2019} or restrict admissible
deviations through tractable $\Phi$-equilibrium
concepts~\cite{CaiDaskalakisLuoWeiZheng2024}.

More closely related to our work are equilibrium concepts
based on individual first-order optimality conditions.
Nouiehed et al.~\cite{NouiehedSanjabiHuangLeeRazaviyayn2019}
study first-order Nash equilibrium in smooth nonconvex
min-max games. Pang and Scutari~\cite{PangScutari2011}
develop quasi-Nash equilibrium for nonconvex games with side
constraints using optimality conditions and variational
inequalities. Ratliff et al.~\cite{RatliffBurdenSastry2016}
characterize local Nash equilibrium through differential
optimality conditions. Goldstein equilibrium extends this
line of research to finite-scale nonsmooth stationarity in
nonconvex general-sum games, with explicit control over the
neighborhood radius and stationarity tolerance.

\vspace{-2mm}

\paragraph{Nonsmooth minimax optimization.}
In nonconvex-concave minimax problems, first-order methods
are commonly analyzed through stationarity of the primal
value function obtained by maximizing over the second
player's strategy~\cite{LinJinJordan2020}.
Jiang and Chen~\cite{JiangChen2023} develop generalized
optimality conditions for nonsmooth nonconvex-nonconcave
min-max problems and investigate their application to GANs.
Their analysis considers a sequential minimax formulation in
which the response of the maximizing player enters the
optimality conditions of the minimizing player.

Goldstein equilibrium imposes simultaneous first-order
conditions on both players, each minimizing its own loss while
holding the opponent fixed. This formulation accommodates
general-sum interactions without requiring a sequential ordering
or a common minimax objective and permits certification at a
prescribed neighborhood scale.

\vspace{-1mm}

\paragraph{Equilibrium existence under weak regularity.}
Classical results establish mixed Nash equilibrium existence
in compact continuous games~\cite{Glicksberg1952} and under
suitable conditions in discontinuous
games~\cite{DasguptaMaskin1986}. Approximate pure Nash
equilibrium has also been studied in large Lipschitz games,
where individual players have bounded influence on the payoffs
of others~\cite{AzrieliShmaya2013}. The computational and
communication complexity of approximate equilibrium has been
investigated in several settings
\cite{BabichenkoRubinstein2017,DeligkasFearnleySpirakis2020}.

Goldstein equilibrium relaxes first-order stationarity in
the original strategy space. Under own-variable convexity,
Theorem~\ref{thm:approx_nash} connects it to approximate Nash
equilibrium through an explicit bound on unilateral improvement.

\vspace{-1mm}
\paragraph{GAN training and equilibrium certification.}
Game-theoretic analyses of GAN training include two-time-scale
update rules~\cite{Heusel2017}, local convergence and
regularization~\cite{Mescheder2018}, and extragradient methods
based on variational inequalities~\cite{Gidel2019}.
Empirical investigations have also identified rotational
components in the joint gradient field around trained GAN
checkpoints~\cite{Berard2020}, motivating diagnostics that
characterize the local properties of adversarial training.

Grnarova et al.~\cite{Grnarova2019} propose the duality gap
as a game-theoretic measure of GAN performance, characterizing
potential improvements through unilateral deviations in a
zero-sum game. Our certificate provides an upper bound on each
player's finite-scale first-order residual and accommodates
general-sum games.

A conventional gradient norm evaluates first-order information
at a single parameter vector, whereas the Goldstein certificate
considers convex combinations of nearby gradients. This permits
certification at nonsmooth checkpoints where a classical
gradient may be unavailable. The joint certificate provides a
sufficient condition for approximate Goldstein equilibrium in
the fixed empirical game, subject to the one-sided guarantee
of Section~\ref{sec:certificate_interpretation}.
\section{Conclusion}
\label{sec:conclusion}

We introduced Goldstein equilibrium as a finite-scale first-order
solution concept for two-player Lipschitz games with nonsmooth
and nonconvex losses. We established distinct existence guarantees
for Goldstein equilibrium and its projected variant, characterized
the limiting relationship with Clarke stationarity, and derived
an approximate-Nash guarantee under own-variable convexity.

Our finite-sample certificate provides a conservative equilibrium
tolerance at an observed strategy profile. Its one-sided guarantee
allows certification of approximate equilibrium, while a positive
certificate remains compatible with a zero true residual.
Experiments in adversarial learning illustrate the distinction
between first-order certification and generator quality.
Future work includes convergence guarantees, quantitative bounds
on certification accuracy, and extensions to multiplayer games.


\newpage
\bibliographystyle{ACM-Reference-Format} 
\bibliography{ref}

\clearpage
\appendix

\section{Proofs for Section~\ref{sec:theoretical_properties}}
\label{app:theory_proofs}

This appendix provides full proofs for the theoretical results stated
in Section~\ref{sec:theoretical_properties}. The notation and assumptions are those of
the main paper.

\subsection{Closed-Graph Sufficient Conditions}
\label{app:closed_graph}

\paragraph{Proof of Proposition~\ref{prop:closed_graph_sufficient}.}
We prove the claim for player~1; the argument for player~2 is
identical. Recall
\begin{equation*}
    F_1(x_1,x_2)
    :=
    \partial\ell_1(\cdot,x_2)(x_1).
\end{equation*}

First suppose that, for every fixed $x_2$, the function
$\ell_1(\cdot,x_2)$ is convex on an open convex neighborhood
containing the relevant $\delta_0$-enlargement. Let
\begin{equation*}
    x^{(k)}
    =
    \bigl(x_1^{(k)},x_2^{(k)}\bigr)
    \rightarrow
    x=(x_1,x_2)
\end{equation*}
and let
\begin{equation*}
    g_1^{(k)}
    \rightarrow
    g_1,
    \qquad
    g_1^{(k)}
    \in
    F_1\bigl(x^{(k)}\bigr).
\end{equation*}
For a convex locally Lipschitz function, the Clarke subdifferential
coincides with the convex subdifferential. Hence, for every admissible
$y_1$,
\begin{equation}
\label{eq:app_subgradient_ineq}
    \ell_1(y_1,x_2^{(k)})
    \ge
    \ell_1(x_1^{(k)},x_2^{(k)})
    +
    \left\langle
        g_1^{(k)},
        y_1-x_1^{(k)}
    \right\rangle .
\end{equation}
Assumption~\ref{ass:lipschitz_game} implies continuity of $\ell_1$ on
the relevant neighborhood. Taking $k\rightarrow\infty$ in
\eqref{eq:app_subgradient_ineq} therefore gives
\begin{equation*}
    \ell_1(y_1,x_2)
    \ge
    \ell_1(x_1,x_2)
    +
    \left\langle
        g_1,
        y_1-x_1
    \right\rangle
\end{equation*}
for every admissible $y_1$. Thus
\begin{equation*}
    g_1
    \in
    \partial\ell_1(\cdot,x_2)(x_1)
    =
    F_1(x_1,x_2),
\end{equation*}
and the graph of $F_1$ is closed.

Now suppose instead that $\ell_1$ is continuously differentiable in
$x_1$ and that $\nabla_{x_1}\ell_1$ is jointly continuous in
$(x_1,x_2)$. Then
\begin{equation*}
    F_1(x_1,x_2)
    =
    \left\{
        \nabla_{x_1}\ell_1(x_1,x_2)
    \right\}.
\end{equation*}
If
\begin{equation*}
    x^{(k)}\rightarrow x,
    \qquad
    g_1^{(k)}
    =
    \nabla_{x_1}\ell_1(x^{(k)})
    \rightarrow g_1,
\end{equation*}
joint continuity gives
\begin{equation*}
    g_1
    =
    \nabla_{x_1}\ell_1(x)
    \in
    F_1(x).
\end{equation*}
Hence the graph is closed in this case as well.
\hfill$\square$

\subsection{Existence of Goldstein Equilibrium}
\label{app:existence}

\paragraph{Proof of Theorem~\ref{thm:existence}.}
We first prove existence of a projected Goldstein equilibrium for
$\delta=\varepsilon=0$. Define the projected Clarke
subdifferentials
\begin{equation*}
    \Phi_1(x)
    :=
    \pi_1\partial\ell_1(x),
    \qquad
    \Phi_2(x)
    :=
    \pi_2\partial\ell_2(x),
\end{equation*}
and their Cartesian product
\begin{equation*}
    \Phi(x)
    :=
    \Phi_1(x)\times\Phi_2(x).
\end{equation*}
Each element $g=(g_1,g_2)\in\Phi(x)$ contains one projected
subgradient for each player at the common strategy profile $x$.

For a locally Lipschitz function, the Clarke subdifferential has
nonempty, compact, convex values and a closed graph. Since
coordinate projections are continuous and linear, $\Phi_1(x)$ and
$\Phi_2(x)$ are also nonempty, compact, and convex.

We next verify that their graphs are closed. Consider, for example,
$\Phi_1$. Suppose
\begin{equation*}
    x^{(k)}\rightarrow x,
    \qquad
    g_1^{(k)}\rightarrow g_1,
    \qquad
    g_1^{(k)}\in\Phi_1(x^{(k)}).
\end{equation*}
For every $k$, choose
\begin{equation*}
    v^{(k)}
    \in
    \partial\ell_1(x^{(k)})
\end{equation*}
such that
\begin{equation*}
    \pi_1 v^{(k)}
    =
    g_1^{(k)}.
\end{equation*}
Since $\ell_1$ is Lipschitz on a neighborhood of the compact set $X$,
its Clarke subgradients are uniformly bounded there. Thus
$\{v^{(k)}\}$ admits a convergent subsequence, which we denote by
\begin{equation*}
    v^{(k_j)}
    \rightarrow
    v.
\end{equation*}
Closedness of the Clarke-subdifferential graph gives
\begin{equation*}
    v\in\partial\ell_1(x).
\end{equation*}
By continuity of the coordinate projection,
\begin{equation*}
    g_1
    =
    \lim_{j\to\infty}\pi_1v^{(k_j)}
    =
    \pi_1v
    \in
    \Phi_1(x).
\end{equation*}
Thus $\Phi_1$ has a closed graph, and the same argument applies to
$\Phi_2$. Since convergence in the Cartesian product is
componentwise, $\Phi$ also has a closed graph and nonempty,
compact, convex values.

Uniform boundedness implies that there exists a closed Euclidean
ball
\begin{equation*}
    B
    \subset
    \mathbb{R}^{d_1+d_2}
\end{equation*}
such that
\begin{equation*}
    \Phi(x)
    \subseteq
    B
    \qquad
    \text{for every }x\in X.
\end{equation*}

Let $\Pi_X$ denote the Euclidean projection onto $X$. Consider
the auxiliary set-valued mapping
\begin{equation}
\label{eq:app_H}
    \begin{aligned}
        H &: X\times B
        \rightrightarrows
        X\times B, \\
        H(x,g)
        &:=
        \left\{
            \Pi_X(x-g)
        \right\}
        \times
        \Phi(x).
    \end{aligned}
\end{equation}
The first component projects the updated strategy profile onto
the feasible set $X$, while the second component collects the
admissible projected subgradient profiles at $x$.

The domain $X\times B$ is nonempty, compact, and convex.
Moreover, since $\Phi(x)$ is nonempty, compact, and convex,
the same properties hold for $H(x,g)$.

We now verify explicitly that $H$ has a closed graph. Consider
sequences satisfying
\begin{equation*}
    (x^{(k)},g^{(k)})
    \rightarrow
    (x,g)
\end{equation*}
and
\begin{equation*}
    (y^{(k)},h^{(k)})
    \rightarrow
    (y,h),
\end{equation*}
with
\begin{equation*}
    (y^{(k)},h^{(k)})
    \in
    H(x^{(k)},g^{(k)})
\end{equation*}
for every $k$. By the definition of $H$ in
\eqref{eq:app_H},
\begin{equation*}
    y^{(k)}
    =
    \Pi_X(x^{(k)}-g^{(k)}),
    \qquad
    h^{(k)}
    \in
    \Phi(x^{(k)}).
\end{equation*}
Since $X$ is nonempty, closed, and convex, the Euclidean
projection $\Pi_X$ is continuous. Consequently,
\begin{equation*}
    y
    =
    \lim_{k\to\infty}
    \Pi_X(x^{(k)}-g^{(k)})
    =
    \Pi_X(x-g).
\end{equation*}
Furthermore, closedness of the graph of $\Phi$ implies
\begin{equation*}
    h\in\Phi(x).
\end{equation*}
Combining these two conclusions yields
\begin{equation*}
    (y,h)
    \in
    \left\{
        \Pi_X(x-g)
    \right\}
    \times
    \Phi(x)
    =
    H(x,g).
\end{equation*}
Hence $H$ has a closed graph.

All the hypotheses of the Kakutani--Glicksberg fixed-point
theorem~\cite{Glicksberg1952} are therefore satisfied.
Consequently, there exists
\begin{equation*}
    (x^*,g^*)
    \in
    X\times B
\end{equation*}
such that
\begin{equation*}
    (x^*,g^*)
    \in
    H(x^*,g^*).
\end{equation*}
Hence
\begin{equation}
\label{eq:app_projection_fp}
    x^*
    =
    \Pi_X(x^*-g^*),
    \qquad
    g^*
    \in
    \Phi(x^*).
\end{equation}

The characterization of Euclidean projection onto a closed convex
set states that
\begin{equation*}
    z=\Pi_X(y)
    \quad\Longleftrightarrow\quad
    y-z\in N_X(z).
\end{equation*}
Applying this characterization to
\eqref{eq:app_projection_fp} gives
\begin{equation*}
    -g^*
    \in
    N_X(x^*).
\end{equation*}
Because
\begin{equation*}
    X=X_1\times X_2,
\end{equation*}
the normal cone decomposes as
\begin{equation*}
    N_X(x^*)
    =
    N_{X_1}(x_1^*)
    \times
    N_{X_2}(x_2^*).
\end{equation*}
Writing
\begin{equation*}
    g^*
    =
    (g_1^*,g_2^*),
\end{equation*}
with
\begin{equation*}
    g_1^*
    \in
    \pi_1\partial\ell_1(x^*),
    \qquad
    g_2^*
    \in
    \pi_2\partial\ell_2(x^*),
\end{equation*}
we obtain
\begin{equation*}
    0
    \in
    \pi_1\partial\ell_1(x^*)
    +
    N_{X_1}(x_1^*)
\end{equation*}
and
\begin{equation*}
    0
    \in
    \pi_2\partial\ell_2(x^*)
    +
    N_{X_2}(x_2^*).
\end{equation*}
Therefore
\begin{equation*}
    x^*
    \in
    \mathrm{PGE}_{0,0}.
\end{equation*}

For every $\delta\in[0,\delta_0]$,
\begin{equation*}
    \partial\ell_i(x^*)
    \subseteq
    \partial_\delta\ell_i(x^*),
    \qquad i\in\{1,2\},
\end{equation*}
and increasing $\varepsilon$ only relaxes the residual requirement.
Thus
\begin{equation*}
    x^*
    \in
    \mathrm{PGE}_{\delta,\varepsilon}
\end{equation*}
for every admissible $\delta$ and $\varepsilon\ge0$.

For Goldstein equilibrium, suppose additionally that
Assumption~\ref{ass:closed_graph} holds. Define the own-variable
Clarke subdifferentials
\begin{equation*}
    F_1(x_1,x_2)
    :=
    \partial\ell_1(\cdot,x_2)(x_1),
\end{equation*}
\begin{equation*}
    F_2(x_1,x_2)
    :=
    \partial\ell_2(x_1,\cdot)(x_2),
\end{equation*}
and their Cartesian product
\begin{equation*}
    F(x)
    :=
    F_1(x)\times F_2(x).
\end{equation*}
The sets $F_1(x)$ and $F_2(x)$ are nonempty, compact, and convex.
Assumption~\ref{ass:closed_graph} ensures that their graphs are
closed, while Assumption~\ref{ass:lipschitz_game} gives uniform
boundedness. Consequently, $F$ has nonempty, compact, convex
values and a closed graph.

Replacing $\Phi$ by $F$ in \eqref{eq:app_H}, and enlarging
$B$ if necessary to contain $F(x)$ for every $x\in X$, yields
the set-valued mapping
\begin{equation*}
    H_F(x,g)
    :=
    \left\{
        \Pi_X(x-g)
    \right\}
    \times
    F(x).
\end{equation*}
The preceding closed-graph argument applies unchanged to $H_F$.
The same fixed-point theorem therefore yields a pair
$(x^*,g^*)\in X\times B$ satisfying
\begin{equation*}
    x^*
    =
    \Pi_X(x^*-g^*),
    \qquad
    g^*
    \in
    F(x^*).
\end{equation*}
Applying the projection characterization and the product
decomposition of the normal cone once again gives
\begin{equation*}
    0
    \in
    \partial\ell_1(\cdot,x_2^*)(x_1^*)
    +
    N_{X_1}(x_1^*)
\end{equation*}
and
\begin{equation*}
    0
    \in
    \partial\ell_2(x_1^*,\cdot)(x_2^*)
    +
    N_{X_2}(x_2^*).
\end{equation*}
Thus
\begin{equation*}
    x^*
    \in
    \mathrm{GE}_{0,0}.
\end{equation*}
Since the own-variable Goldstein subdifferentials contain the
corresponding Clarke subdifferentials for every admissible
$\delta$, we conclude that
\begin{equation*}
    x^*
    \in
    \mathrm{GE}_{\delta,\varepsilon}
\end{equation*}
for every admissible $(\delta,\varepsilon)$.
\hfill$\square$

\subsection{Hierarchy}
\label{app:hierarchy}

\paragraph{Proof of Proposition~\ref{prop:hierarchy}.}
Let
\begin{equation*}
    0\le\delta\le\delta'\le\delta_0.
\end{equation*}
For each player, the defining neighborhood for the
$\delta$-Goldstein subdifferential is contained in the defining
neighborhood for the $\delta'$-Goldstein subdifferential. Hence
\begin{equation*}
    \partial_\delta^{x_i}\ell_i
    \subseteq
    \partial_{\delta'}^{x_i}\ell_i
\end{equation*}
for the own-variable construction, and
\begin{equation*}
    \pi_i\partial_\delta\ell_i
    \subseteq
    \pi_i\partial_{\delta'}\ell_i
\end{equation*}
for the projected construction. Adding the same normal cone preserves
the inclusions, so the corresponding distance from the origin cannot
increase. If also
\begin{equation*}
    \varepsilon\le\varepsilon',
\end{equation*}
every profile satisfying the $(\delta,\varepsilon)$ residual
condition therefore satisfies the $(\delta',\varepsilon')$ condition.
This proves both stated inclusions.

Finally, a Clarke-stationary equilibrium belongs to
$\mathrm{GE}_{0,0}$, and the first inclusion then implies membership
in every $\mathrm{GE}_{\delta,\varepsilon}$.
\hfill$\square$

\subsection{Limit of Goldstein Equilibrium}
\label{app:limit}

\paragraph{Proof of Theorem~\ref{thm:ge_limit}.}
Let
\begin{equation*}
    x^{(k)}
    =
    \bigl(x_1^{(k)},x_2^{(k)}\bigr)
    \in
    \mathrm{GE}_{\delta_k,\varepsilon_k}
\end{equation*}
with
\begin{equation*}
    \delta_k\rightarrow0,
    \qquad
    \varepsilon_k\rightarrow0,
    \qquad
    x^{(k)}\rightarrow
    x^\infty
    =
    (x_1^\infty,x_2^\infty).
\end{equation*}

We prove Clarke stationarity for player~1. By the definition of
Goldstein equilibrium, there exist
\begin{equation*}
    h_1^{(k)}
    \in
    \partial_{\delta_k}^{x_1}
    \ell_1(\cdot,x_2^{(k)})(x_1^{(k)})
\end{equation*}
and
\begin{equation*}
    n_1^{(k)}
    \in
    N_{X_1}(x_1^{(k)})
\end{equation*}
such that
\begin{equation}
\label{eq:app_residual_to_zero}
    \left\|
        h_1^{(k)}
        +
        n_1^{(k)}
    \right\|
    \le
    \varepsilon_k.
\end{equation}

By Carath\'eodory's theorem~\cite{BoydVandenberghe2004},
$h_1^{(k)}$ can be represented as a convex combination of at most
$d_1+1$ vectors. Padding with zero coefficients if necessary, write
\begin{equation}
\label{eq:app_caratheodory}
    h_1^{(k)}
    =
    \sum_{j=1}^{d_1+1}
    \alpha_j^{(k)}
    g_j^{(k)},
\end{equation}
where
\begin{equation*}
    \alpha_j^{(k)}\ge0,
    \qquad
    \sum_{j=1}^{d_1+1}
    \alpha_j^{(k)}
    =
    1,
\end{equation*}
and
\begin{equation*}
    g_j^{(k)}
    \in
    \partial\ell_1(\cdot,x_2^{(k)})(y_j^{(k)})
\end{equation*}
for points satisfying
\begin{equation*}
    \left\|
        y_j^{(k)}
        -
        x_1^{(k)}
    \right\|
    \le
    \delta_k.
\end{equation*}

Because
\begin{equation*}
    x_1^{(k)}
    \rightarrow
    x_1^\infty
\end{equation*}
and $\delta_k\rightarrow0$, we have
\begin{equation*}
    y_j^{(k)}
    \rightarrow
    x_1^\infty
\end{equation*}
for every $j$. Hence
\begin{equation*}
    \bigl(y_j^{(k)},x_2^{(k)}\bigr)
    \rightarrow
    (x_1^\infty,x_2^\infty).
\end{equation*}

The own-variable Lipschitz constant $L_1$ uniformly bounds every
Clarke subgradient of the slices, so
\begin{equation*}
    \|g_j^{(k)}\|
    \le
    L_1.
\end{equation*}
The coefficients lie in the compact simplex and the subgradients are
uniformly bounded. Passing to a common subsequence, we may therefore
assume
\begin{equation*}
    \alpha_j^{(k)}
    \rightarrow
    \alpha_j^\infty,
    \qquad
    g_j^{(k)}
    \rightarrow
    g_j^\infty
\end{equation*}
for every $j$.

By Assumption~\ref{ass:closed_graph},
\begin{equation*}
    g_j^\infty
    \in
    \partial\ell_1(\cdot,x_2^\infty)(x_1^\infty).
\end{equation*}
Taking limits in \eqref{eq:app_caratheodory} gives
\begin{equation*}
    h_1^{(k)}
    \rightarrow
    h_1^\infty
    :=
    \sum_{j=1}^{d_1+1}
    \alpha_j^\infty g_j^\infty.
\end{equation*}
Since the Clarke subdifferential is convex,
\begin{equation*}
    h_1^\infty
    \in
    \partial\ell_1(\cdot,x_2^\infty)(x_1^\infty).
\end{equation*}

Equation~\eqref{eq:app_residual_to_zero} and boundedness of
$h_1^{(k)}$ imply boundedness of $n_1^{(k)}$. Passing to a further
subsequence if necessary,
\begin{equation*}
    n_1^{(k)}
    \rightarrow
    n_1^\infty.
\end{equation*}
The normal-cone mapping of a closed convex set has a closed graph, so
\begin{equation*}
    n_1^\infty
    \in
    N_{X_1}(x_1^\infty).
\end{equation*}
Taking limits in \eqref{eq:app_residual_to_zero} and using
$\varepsilon_k\rightarrow0$ yields
\begin{equation*}
    h_1^\infty+n_1^\infty=0.
\end{equation*}
Therefore
\begin{equation*}
    0
    \in
    \partial\ell_1(\cdot,x_2^\infty)(x_1^\infty)
    +
    N_{X_1}(x_1^\infty).
\end{equation*}

Repeating the same argument for player~2 gives
\begin{equation*}
    0
    \in
    \partial\ell_2(x_1^\infty,\cdot)(x_2^\infty)
    +
    N_{X_2}(x_2^\infty).
\end{equation*}
Thus $x^\infty$ is a Clarke-stationary equilibrium.
\hfill$\square$

\subsection{Counterexample to the Limiting Property}
\label{app:counterexample}

We provide the full counterexample used after
Theorem~\ref{thm:ge_limit}. Let
\begin{equation*}
    X_1=X_2=[-1,1]
\end{equation*}
and consider the two-player zero-sum game generated by
\begin{equation}
\label{eq:app_counterexample_f}
    f(x_1,x_2)
    :=
    2x_1
    +
    |x_1-x_2|
    -
    |x_1+x_2|,
\end{equation}
with
\begin{equation*}
    \ell_1=f,
    \qquad
    \ell_2=-f.
\end{equation*}

For $x_2>0$ and $|x_1|\le x_2$,
\begin{equation*}
    |x_1-x_2|
    =
    x_2-x_1,
    \qquad
    |x_1+x_2|
    =
    x_1+x_2.
\end{equation*}
Substitution into \eqref{eq:app_counterexample_f} gives
\begin{equation*}
    f(x_1,x_2)
    =
    0.
\end{equation*}
Thus, whenever $\delta<x_2$, the entire $\delta$-neighborhood of
$x_1=0$ lies in a flat region of player~1's own-variable slice.
Consequently,
\begin{equation*}
    0
    \in
    \partial_\delta^{x_1}
    f(\cdot,x_2)(0).
\end{equation*}

Moreover,
\begin{equation*}
    f(0,x_2)
    =
    |x_2|-|x_2|
    =
    0
    \qquad
    \text{for all }x_2\in[-1,1].
\end{equation*}
Hence player~2's own-variable loss is constant when $x_1=0$, and
its Goldstein residual is also zero.

Choose
\begin{equation*}
    x^{(k)}
    :=
    \left(
        0,\frac{1}{k}
    \right)
\end{equation*}
and any sequence satisfying
\begin{equation*}
    0<\delta_k<\frac{1}{k}.
\end{equation*}
Both players then have zero own-variable Goldstein residual, so
\begin{equation*}
    x^{(k)}
    \in
    \mathrm{GE}_{\delta_k,0}.
\end{equation*}
However,
\begin{equation*}
    x^{(k)}
    \rightarrow
    (0,0),
\end{equation*}
while
\begin{equation*}
    f(x_1,0)
    =
    2x_1.
\end{equation*}
Therefore
\begin{equation*}
    \partial f(\cdot,0)(0)
    =
    \{2\},
\end{equation*}
so player~1 is not Clarke stationary at the limiting profile.

The failure is exactly a failure of
Assumption~\ref{ass:closed_graph}: for every $x_2>0$,
\begin{equation*}
    \partial f(\cdot,x_2)(0)
    =
    \{0\},
\end{equation*}
whereas
\begin{equation*}
    \partial f(\cdot,0)(0)
    =
    \{2\}.
\end{equation*}
Thus
\begin{equation*}
    \left(0,\frac{1}{k}\right)
    \rightarrow
    (0,0),
    \qquad
    0
    \in
    F_1\left(0,\frac{1}{k}\right),
\end{equation*}
but
\begin{equation*}
    0
    \notin
    F_1(0,0).
\end{equation*}
Hence the partial Clarke map does not have a closed graph.

\subsection{Approximate Nash Guarantee}
\label{app:approx_nash}

\paragraph{Proof of Theorem~\ref{thm:approx_nash}.}
We prove the bound for player~1. The argument for player~2 is
identical.

Since
\begin{equation*}
    x^*
    \in
    \mathrm{GE}_{\delta,\varepsilon},
\end{equation*}
there exist
\begin{equation*}
    g_1
    \in
    \partial_\delta^{x_1}
    \ell_1(\cdot,x_2^*)(x_1^*)
\end{equation*}
and
\begin{equation*}
    n_1
    \in
    N_{X_1}(x_1^*)
\end{equation*}
such that
\begin{equation}
\label{eq:app_ge_residual}
    \|g_1+n_1\|
    \le
    \varepsilon.
\end{equation}

By the definition of the Goldstein subdifferential and
Carath\'eodory's theorem, there exist points $z_j$, subgradients
$v_j$, and coefficients $\alpha_j$ satisfying
\begin{equation*}
    \|z_j-x_1^*\|
    \le
    \delta,
\end{equation*}
\begin{equation*}
    v_j
    \in
    \partial\ell_1(\cdot,x_2^*)(z_j),
\end{equation*}
\begin{equation*}
    \alpha_j\ge0,
    \qquad
    \sum_j\alpha_j=1,
\end{equation*}
and
\begin{equation}
\label{eq:app_g_convex}
    g_1
    =
    \sum_j
    \alpha_jv_j.
\end{equation}

Because $\delta\le\delta_0$ and $x_1^*\in X_1$, every $z_j$ belongs
to the $\delta_0$-enlargement of $X_1$, which is contained in
$V_1$. Hence convexity of $\ell_1(\cdot,x_2^*)$ gives, for every
$y_1\in X_1$,
\begin{equation}
\label{eq:app_convexity}
    \ell_1(y_1,x_2^*)
    \ge
    \ell_1(z_j,x_2^*)
    +
    \left\langle
        v_j,
        y_1-z_j
    \right\rangle.
\end{equation}
Decompose
\begin{equation*}
    y_1-z_j
    =
    (y_1-x_1^*)
    +
    (x_1^*-z_j).
\end{equation*}
Then \eqref{eq:app_convexity} becomes
\begin{equation}
\label{eq:app_convexity_expand}
\begin{split}
    \ell_1(y_1,x_2^*)
    \ge\;&
    \ell_1(z_j,x_2^*)
    +
    \left\langle
        v_j,
        y_1-x_1^*
    \right\rangle \\
    &+
    \left\langle
        v_j,
        x_1^*-z_j
    \right\rangle.
\end{split}
\end{equation}

Since $\ell_1(\cdot,x_2^*)$ is $L_1$-Lipschitz,
\begin{equation}
\label{eq:app_value_lip}
    \ell_1(z_j,x_2^*)
    \ge
    \ell_1(x_1^*,x_2^*)
    -
    L_1\delta.
\end{equation}
Moreover, for a convex $L_1$-Lipschitz function, every subgradient
has norm at most $L_1$. Hence
\begin{equation}
\label{eq:app_subgradient_error}
    \left\langle
        v_j,
        x_1^*-z_j
    \right\rangle
    \ge
    -
    \|v_j\|
    \|x_1^*-z_j\|
    \ge
    -L_1\delta.
\end{equation}
Combining
\eqref{eq:app_convexity_expand}-\eqref{eq:app_subgradient_error}
gives
\begin{equation}
\label{eq:app_single_v}
    \ell_1(y_1,x_2^*)
    \ge
    \ell_1(x_1^*,x_2^*)
    +
    \left\langle
        v_j,
        y_1-x_1^*
    \right\rangle
    -
    2L_1\delta.
\end{equation}
Multiplying by $\alpha_j$, summing over $j$, and using
\eqref{eq:app_g_convex} yields
\begin{equation}
\label{eq:app_g_bound}
    \ell_1(y_1,x_2^*)
    \ge
    \ell_1(x_1^*,x_2^*)
    +
    \left\langle
        g_1,
        y_1-x_1^*
    \right\rangle
    -
    2L_1\delta.
\end{equation}

Let
\begin{equation*}
    r_1
    :=
    g_1+n_1.
\end{equation*}
Since
\begin{equation*}
    n_1
    \in
    N_{X_1}(x_1^*),
\end{equation*}
the normal-cone inequality gives
\begin{equation*}
    \left\langle
        n_1,
        y_1-x_1^*
    \right\rangle
    \le
    0.
\end{equation*}
Therefore
\begin{equation*}
\begin{split}
    \left\langle
        g_1,
        y_1-x_1^*
    \right\rangle
    &=
    \left\langle
        r_1,
        y_1-x_1^*
    \right\rangle
    -
    \left\langle
        n_1,
        y_1-x_1^*
    \right\rangle \\
    &\ge
    \left\langle
        r_1,
        y_1-x_1^*
    \right\rangle.
\end{split}
\end{equation*}
By Cauchy-Schwarz, \eqref{eq:app_ge_residual}, and the definition of
$D_1$,
\begin{equation*}
    \left\langle
        r_1,
        y_1-x_1^*
    \right\rangle
    \ge
    -
    \|r_1\|
    \|y_1-x_1^*\|
    \ge
    -
    \varepsilon D_1.
\end{equation*}
Substituting into \eqref{eq:app_g_bound} yields
\begin{equation*}
    \ell_1(y_1,x_2^*)
    \ge
    \ell_1(x_1^*,x_2^*)
    -
    \varepsilon D_1
    -
    2L_1\delta.
\end{equation*}
Equivalently,
\begin{equation*}
    \ell_1(x_1^*,x_2^*)
    -
    \ell_1(y_1,x_2^*)
    \le
    \varepsilon D_1
    +
    2L_1\delta.
\end{equation*}

Applying the same argument to player~2 gives, for every
$y_2\in X_2$,
\begin{equation*}
    \ell_2(x_1^*,x_2^*)
    -
    \ell_2(x_1^*,y_2)
    \le
    \varepsilon D_2
    +
    2L_2\delta.
\end{equation*}
Thus neither player can improve its loss by more than
\begin{equation*}
    \eta
    =
    \max
    \left\{
        \varepsilon D_1+2L_1\delta,\,
        \varepsilon D_2+2L_2\delta
    \right\},
\end{equation*}
and $x^*$ is an $\eta$-Nash equilibrium.
\hfill$\square$

\section{Proofs for Section~\ref{sec:gan_lipschitz}}
\label{app:gan_proofs}

This section provides the full derivation of
Proposition~\ref{prop:gan_lipschitz}.

Recall that the generator is
\begin{equation*}
    G_{\theta_G}(z)
    =
    W_2^G
    \tanh(W_1^G z+b_1^G)
    +
    b_2^G,
\end{equation*}
while the discriminator score is
\begin{equation*}
    s_D(\theta_D,x)
    =
    {w_2^D}^{\!\top}
    \sigma_D(W_1^D x+b_1^D)
    +
    b_2^D,
\end{equation*}
with
\begin{equation*}
    \sigma_D\in\{\mathrm{ReLU},\tanh\}.
\end{equation*}
The discriminator output is
\begin{equation*}
    D_{\theta_D}(x)
    =
    \tau(s_D(\theta_D,x)),
\end{equation*}
where $\tau$ is the logistic sigmoid.

The player losses are
\begin{equation*}
\begin{split}
    \ell_D(\theta_G,\theta_D)
    ={}&
    -\mathbb{E}_{x\sim p_{\mathrm{data}}}
        \log D_{\theta_D}(x) \\
    &-
    \mathbb{E}_{z\sim p_z}
        \log
        \left(
            1-D_{\theta_D}(G_{\theta_G}(z))
        \right),
\end{split}
\end{equation*}
and
\begin{equation*}
    \ell_G(\theta_G,\theta_D)
    =
    -
    \mathbb{E}_{z\sim p_z}
        \log
        D_{\theta_D}(G_{\theta_G}(z)).
\end{equation*}

Let
\begin{equation*}
    \beta:=B+\delta_0.
\end{equation*}
Every parameter vector in the closed $\delta_0$-enlargement of the
parameter cages therefore has Euclidean norm at most $\beta$. We also
define
\begin{equation*}
    M_X
    :=
    \left(
        \mathbb{E}_{x\sim p_{\mathrm{data}}}
        \|x\|^2
    \right)^{1/2},
    \qquad
    M_Z
    :=
    \left(
        \mathbb{E}_{z\sim p_z}
        \|z\|^2
    \right)^{1/2},
\end{equation*}
and assume $M_X,M_Z<\infty$.

\subsection{Generator Output Bound}

Because $|\tanh(a)|\le1$, if the hidden layer has width $h$, then
\begin{equation*}
    \left\|
        \tanh(W_1^Gz+b_1^G)
    \right\|
    \le
    \sqrt{h}.
\end{equation*}
Since
\begin{equation*}
    \|W_2^G\|\le\beta,
    \qquad
    \|b_2^G\|\le\beta,
\end{equation*}
we obtain
\begin{equation*}
\begin{split}
    \|G_{\theta_G}(z)\|
    &\le
    \|W_2^G\|
    \left\|
        \tanh(W_1^Gz+b_1^G)
    \right\|
    +
    \|b_2^G\| \\
    &\le
    \beta\sqrt{h}+\beta.
\end{split}
\end{equation*}
Thus
\begin{equation}
\label{eq:app_R_infty}
    \|G_{\theta_G}(z)\|
    \le
    R_\infty
    :=
    \beta(\sqrt{h}+1).
\end{equation}

\subsection{Discriminator Lipschitz Bound}

For a fixed input $x$, write
\begin{equation*}
    s_D(\theta_D,x)
    =
    {w_2^D}^{\!\top}\sigma_D(a)+b_2^D,
    \qquad
    a:=W_1^Dx+b_1^D.
\end{equation*}
Both ReLU and $\tanh$ are $1$-Lipschitz, and every scalar Clarke
derivative of either activation has magnitude at most one. We bound
the four parameter blocks of the score separately.

For the output weights,
\begin{equation*}
    \partial_{w_2^D}s_D(\theta_D,x)
    =
    \sigma_D(a).
\end{equation*}
Since
\begin{equation*}
    \|\sigma_D(a)\|
    \le
    \|a\|
    \le
    \|W_1^D\|\,\|x\|+\|b_1^D\|
    \le
    \beta\|x\|+\beta,
\end{equation*}
we have
\begin{equation}
\label{eq:app_w2_bound}
    \left\|
        \partial_{w_2^D}s_D
    \right\|
    \le
    \beta\|x\|+\beta.
\end{equation}

For the first-layer weights, any corresponding Clarke subgradient has
the form
\begin{equation*}
    \partial_{W_1^D}s_D
    =
    \left(
        w_2^D\odot\xi
    \right)x^\top,
\end{equation*}
where $|\xi_j|\le1$. Therefore
\begin{equation}
\label{eq:app_W1_bound}
    \left\|
        \partial_{W_1^D}s_D
    \right\|
    \le
    \|w_2^D\|\,\|x\|
    \le
    \beta\|x\|.
\end{equation}
Similarly,
\begin{equation}
\label{eq:app_b1_bound}
    \left\|
        \partial_{b_1^D}s_D
    \right\|
    \le
    \|w_2^D\|
    \le
    \beta,
\end{equation}
and
\begin{equation}
\label{eq:app_b2_bound}
    \left|
        \partial_{b_2^D}s_D
    \right|
    =
    1.
\end{equation}

Combining
\eqref{eq:app_w2_bound}-\eqref{eq:app_b2_bound} yields
\begin{equation}
\label{eq:app_Ls}
    \|\partial_{\theta_D}s_D(\theta_D,x)\|
    \le
    L_s(\|x\|),
\end{equation}
where
\begin{equation*}
    L_s(t)
    :=
    \sqrt{
        (\beta t+\beta)^2
        +
        (\beta t)^2
        +
        \beta^2
        +
        1
    }.
\end{equation*}

The scalar logistic losses used by the discriminator are
\begin{equation*}
    \varphi_{\mathrm{real}}(s)
    :=
    -\log\tau(s),
    \qquad
    \varphi_{\mathrm{fake}}(s)
    :=
    -\log(1-\tau(s)).
\end{equation*}
Their derivatives satisfy
\begin{equation*}
    |\varphi_{\mathrm{real}}'(s)|
    =
    1-\tau(s)
    \le1,
    \qquad
    |\varphi_{\mathrm{fake}}'(s)|
    =
    \tau(s)
    \le1.
\end{equation*}
Hence both are $1$-Lipschitz in the discriminator score.

For the real-data term, Cauchy-Schwarz gives
\begin{equation*}
    \mathbb{E}
    L_s(\|x\|)
    \le
    \sqrt{
        \mathbb{E}
        L_s(\|x\|)^2
    }.
\end{equation*}
Moreover,
\begin{equation*}
\begin{split}
    \mathbb{E}L_s(\|x\|)^2
    ={}&
    2\beta^2\mathbb{E}\|x\|^2
    +
    2\beta^2\mathbb{E}\|x\| \\
    &+
    2\beta^2+1.
\end{split}
\end{equation*}
Since
\begin{equation*}
    \mathbb{E}\|x\|
    \le
    \left(
        \mathbb{E}\|x\|^2
    \right)^{1/2}
    =
    M_X,
\end{equation*}
it follows that
\begin{equation*}
    \mathbb{E}L_s(\|x\|)
    \le
    L_s(M_X).
\end{equation*}
Thus the real-data term has discriminator Lipschitz constant at most
$L_s(M_X)$.

For the fake-data term,
\eqref{eq:app_R_infty} implies
\begin{equation*}
    \|G_{\theta_G}(z)\|
    \le
    R_\infty
\end{equation*}
uniformly in $z$. Therefore its discriminator Lipschitz constant is at
most $L_s(R_\infty)$. Summing the two terms gives
\begin{equation}
\label{eq:app_LD}
    L_D
    \le
    L_s(M_X)+L_s(R_\infty).
\end{equation}

\subsection{Generator Lipschitz Bound}

We now hold $\theta_D$ fixed and bound the generator loss with respect
to $\theta_G$. The scalar non-saturating generator loss
\begin{equation*}
    \varphi_G(s)
    :=
    -\log\tau(s)
\end{equation*}
satisfies
\begin{equation*}
    |\varphi_G'(s)|
    =
    1-\tau(s)
    \le1.
\end{equation*}
It therefore suffices to bound the parameter derivative of the
composed score
\begin{equation*}
    s_D(
        \theta_D,
        G_{\theta_G}(z)
    ).
\end{equation*}

Let
\begin{equation*}
    q
    :=
    W_1^Gz+b_1^G,
    \qquad
    h_G
    :=
    \tanh(q),
\end{equation*}
so that
\begin{equation*}
    G_{\theta_G}(z)
    =
    W_2^Gh_G+b_2^G.
\end{equation*}

At differentiability points of the discriminator, its score derivative
with respect to the input is
\begin{equation*}
    \nabla_xs_D(\theta_D,x)
    =
    {W_1^D}^{\!\top}
    \left(
        w_2^D\odot\xi_D
    \right),
\end{equation*}
where $|\xi_{D,j}|\le1$. The same norm bound applies to all Clarke
subgradients at nonsmooth points. Hence
\begin{equation}
\label{eq:app_score_input_grad}
    \left\|
        \partial_xs_D(\theta_D,x)
    \right\|
    \le
    \|W_1^D\|
    \|w_2^D\|
    \le
    \beta^2.
\end{equation}
Let
\begin{equation*}
    r
    \in
    \partial_x
    s_D(
        \theta_D,
        G_{\theta_G}(z)
    ),
\end{equation*}
so that
\begin{equation*}
    \|r\|
    \le
    \beta^2.
\end{equation*}

For the hidden-layer parameters, using
$\|\tanh'(q)\|_\infty\le1$ gives
\begin{equation*}
    \partial_{b_1^G}s_D
    =
    {W_2^G}^{\!\top}r
    \odot
    \tanh'(q),
\end{equation*}
and therefore
\begin{equation}
\label{eq:app_G_b1}
    \left\|
        \partial_{b_1^G}s_D
    \right\|
    \le
    \beta^3.
\end{equation}
Similarly,
\begin{equation*}
    \partial_{W_1^G}s_D
    =
    \left(
        {W_2^G}^{\!\top}r
        \odot
        \tanh'(q)
    \right)z^\top,
\end{equation*}
so
\begin{equation}
\label{eq:app_G_W1}
    \left\|
        \partial_{W_1^G}s_D
    \right\|
    \le
    \beta^3\|z\|.
\end{equation}

For the second-layer parameters,
\begin{equation*}
    \partial_{W_2^G}s_D
    =
    r h_G^\top,
    \qquad
    \partial_{b_2^G}s_D
    =
    r.
\end{equation*}
To bound $h_G$, we use the fact that $\tanh$ is $1$-Lipschitz and
$\tanh(0)=0$. Hence
\begin{equation*}
\begin{split}
    \|h_G\|
    &=
    \|\tanh(q)\| \\
    &\le
    \|q\| \\
    &\le
    \|W_1^G\|\,\|z\|
    +
    \|b_1^G\| \\
    &\le
    \beta(\|z\|+1).
\end{split}
\end{equation*}
Consequently,
\begin{equation}
\label{eq:app_G_W2}
    \left\|
        \partial_{W_2^G}s_D
    \right\|
    \le
    \beta^3(\|z\|+1),
\end{equation}
while
\begin{equation}
\label{eq:app_G_b2}
    \left\|
        \partial_{b_2^G}s_D
    \right\|
    \le
    \beta^2.
\end{equation}

Combining
\eqref{eq:app_G_b1}-\eqref{eq:app_G_b2} gives
\begin{equation*}
\begin{split}
    \left\|
        \partial_{\theta_G}
        s_D(
            \theta_D,
            G_{\theta_G}(z)
        )
    \right\|^2
    \le{}&
    \beta^6\|z\|^2
    +
    \beta^6 \\
    &+
    \beta^6(\|z\|+1)^2
    +
    \beta^4.
\end{split}
\end{equation*}
Using
\begin{equation*}
    2\|z\|
    \le
    \|z\|^2+1,
\end{equation*}
we obtain
\begin{equation}
\label{eq:app_generator_pointwise}
    \left\|
        \partial_{\theta_G}
        s_D(
            \theta_D,
            G_{\theta_G}(z)
        )
    \right\|^2
    \le
    3\beta^6\|z\|^2
    +
    3\beta^6
    +
    \beta^4.
\end{equation}

Finally, by Cauchy-Schwarz,
\begin{equation*}
\begin{split}
    \mathbb{E}
    \left\|
        \partial_{\theta_G}
        s_D(
            \theta_D,
            G_{\theta_G}(z)
        )
    \right\|
    &\le
    \sqrt{
        \mathbb{E}
        \left\|
            \partial_{\theta_G}
            s_D(
                \theta_D,
                G_{\theta_G}(z)
            )
        \right\|^2
    } \\
    &\le
    \beta^2
    \sqrt{
        3\beta^2M_Z^2
        +
        3\beta^2
        +
        1
    }.
\end{split}
\end{equation*}
Since the outer non-saturating loss is $1$-Lipschitz in the score,
the same constant bounds the generator loss in its own parameters.
Therefore
\begin{equation}
\label{eq:app_LG}
    L_G
    \le
    \beta^2
    \sqrt{
        3\beta^2M_Z^2
        +
        3\beta^2
        +
        1
    }.
\end{equation}

\subsection{Joint Lipschitz Continuity}

The preceding bounds control the losses in each player's own
parameters. We now verify the joint Lipschitz property required by
Assumption~\ref{ass:lipschitz_game}.

For the generator loss, the bound~\eqref{eq:app_LG} controls variation
with respect to $\theta_G$. Holding $\theta_G$ fixed, the generated
input satisfies
\begin{equation*}
    \|G_{\theta_G}(z)\|\le R_\infty,
\end{equation*}
and the non-saturating loss is $1$-Lipschitz in the discriminator
score. Hence~\eqref{eq:app_Ls} gives
\begin{equation*}
    |\ell_G(\theta_G,\theta_D)
      -\ell_G(\theta_G,\theta_D')|
    \le
    L_s(R_\infty)\|\theta_D-\theta_D'\|.
\end{equation*}
Therefore, for arbitrary
$(\theta_G,\theta_D)$ and $(\theta_G',\theta_D')$,
\begin{equation*}
\begin{split}
    &|\ell_G(\theta_G,\theta_D)
      -\ell_G(\theta_G',\theta_D')| \\
    &\qquad\le
    L_G\|\theta_G-\theta_G'\|
    +
    L_s(R_\infty)\|\theta_D-\theta_D'\|,
\end{split}
\end{equation*}
and thus, by Cauchy--Schwarz,
\begin{equation*}
    |\ell_G(\theta_G,\theta_D)
      -\ell_G(\theta_G',\theta_D')|
    \le
    \sqrt{L_G^2+L_s(R_\infty)^2}\,
    \|(\theta_G,\theta_D)-(\theta_G',\theta_D')\|.
\end{equation*}

For the discriminator loss, $L_D$ controls variation with respect to
$\theta_D$. Its real-data term is independent of $\theta_G$, while
the fake-data term has the same composed-score dependence on
$\theta_G$ as used in the derivation of~\eqref{eq:app_LG}. Since
$-\log(1-\tau(s))$ is also $1$-Lipschitz in $s$, we obtain
\begin{equation*}
    |\ell_D(\theta_G,\theta_D)
      -\ell_D(\theta_G',\theta_D)|
    \le
    L_G\|\theta_G-\theta_G'\|.
\end{equation*}
Consequently,
\begin{equation*}
    |\ell_D(\theta_G,\theta_D)
      -\ell_D(\theta_G',\theta_D')|
    \le
    \sqrt{L_G^2+L_D^2}\,
    \|(\theta_G,\theta_D)-(\theta_G',\theta_D')\|.
\end{equation*}
Hence both player losses are jointly Lipschitz on the enlarged
parameter cages.

\subsection{Extension to an Open Neighborhood}

The preceding calculations use the bound
\begin{equation*}
    \|\theta_G\|,
    \|\theta_D\|
    \le
    \beta
    =
    B+\delta_0
\end{equation*}
on the closed $\delta_0$-enlargement of
$X_G\times X_D$. Since this enlargement is compact, choose any
$\bar\beta>\beta$. There exists an open neighborhood of the closed
enlargement on which all parameter norms are bounded by
$\bar\beta$. Replacing $\beta$ by $\bar\beta$ in the preceding
calculations therefore yields finite Lipschitz constants throughout
that open neighborhood.

For $\sigma_D=\tanh$, the pointwise losses are continuously
differentiable in all network parameters. Moreover, the derivative
bounds derived above provide integrable dominating functions,
uniformly over the enlarged parameter cages: the discriminator
derivatives are dominated by functions of $\|x\|$ with finite
expectation, while the generator derivatives are dominated by a
function of $\|z\|$ with finite expectation. Dominated convergence
therefore permits differentiation under the expectation and implies
joint continuity of the resulting partial gradients. Hence the
smooth sufficient condition of
Proposition~\ref{prop:closed_graph_sufficient} applies to the
$\tanh$ game.

Thus, for either discriminator activation, $\ell_G$ and $\ell_D$ are
locally Lipschitz on an open neighborhood of $X_G\times X_D$ and
admit finite own-variable Lipschitz constants there. This verifies
Assumption~\ref{ass:lipschitz_game} and completes the proof of
Proposition~\ref{prop:gan_lipschitz}.
\hfill$\square$

\end{document}